\documentclass[12pt,english]{article}
\usepackage[T1]{fontenc}
\usepackage[latin9]{inputenc}
\usepackage{units}
\usepackage{amsmath}
\usepackage{amsthm}
\usepackage{amssymb}
\usepackage{geometry}
\usepackage{setspace}
\usepackage[authoryear]{natbib}
\usepackage{microtype}
\makeatletter
\theoremstyle{plain}
\newtheorem{assumption}{\protect\assumptionname}
\theoremstyle{definition}
 \newtheorem{example}{\protect\examplename}
\theoremstyle{remark}
\newtheorem{rem}{\protect\remarkname}
\theoremstyle{definition}
\newtheorem{defn}{\protect\definitionname}
\theoremstyle{definition}
\newtheorem*{example*}{\protect\examplename}
\theoremstyle{plain}
\newtheorem{lem}{\protect\lemmaname}
\theoremstyle{plain}
\newtheorem{thm}{\protect\theoremname}
\theoremstyle{plain}
\newtheorem{prop}{\protect\propositionname}
\theoremstyle{definition}
\newtheorem*{defn*}{\protect\definitionname}
\theoremstyle{plain}
\newtheorem*{fact*}{\protect\factname}

\@ifundefined{date}{}{\date{}}

\usepackage{nicefrac}

\usepackage{setspace}
\usepackage{chngcntr}
\usepackage{lmodern, microtype}
\usepackage{tikz}
\usepackage{tkz-tab}
\usepackage{caption}
\usepackage{subcaption}
\usepackage{graphicx}

\usepackage{amsmath,amsthm,amssymb,amsfonts}

\definecolor{purple}{RGB}{160, 32, 240}
\definecolor{red}{RGB}{204, 0, 0}
\definecolor{blue}{RGB}{0,0,153}
\definecolor{green}{RGB}{0,139,69}
\definecolor{purple}{RGB}{100,65,164}
\definecolor{burgundy}{RGB}{102,0,51}
\definecolor{brown}{RGB}{102,0,51}

\def\D{\mathrm{d}}

\usepackage[colorlinks=true,linkcolor=blue,citecolor=blue,urlcolor=blue,hyperfootnotes=false]{hyperref}

\author{ 
Maxwell Rosenthal\thanks{University of Arizona, Department of Economics. E-mail: \href{mailto:rosenthm@email.arizona.edu}{rosenthm@email.arizona.edu}.}
\medskip\\{March 23, 2019}
}

\makeatother

\usepackage{babel}
\providecommand{\assumptionname}{Assumption}
\providecommand{\definitionname}{Definition}
\providecommand{\examplename}{Example}
\providecommand{\factname}{Fact}
\providecommand{\lemmaname}{Lemma}
\providecommand{\propositionname}{Proposition}
\providecommand{\remarkname}{Remark}
\providecommand{\theoremname}{Theorem}

\begin{document}
\title{{\Large A Revealed Preference Approach to Multidimensional Screening}}

\maketitle
\maketitle

\singlespacing \begin{abstract}  This paper develops a data-driven approach to multidimensional screening. The principal  observes a population of decision makers each choose from a finite number of exogenously-specified sets of allocations, and her beliefs about the agent's preferences are informed by this data.  In our model, there are a multiplicity of preference distributions that are consistent with the principal's observations.  Rather than assign privilege to any one distribution, she evaluates mechanisms by computing their worst-case payoff against the set of distributions that are compatible with the choice data.  
We show that there are circumstances in which the principal can do better than using a mechanism that recreates one of the choice environments in her data set, even if she has no information about the agent's preferences beyond what is implied by the data.  More broadly, we allow for arbitrary domains of preferences, and identify conditions under which \textit{update mechanisms} that use only allocations that are vertically differentiated from the allocations in the principal's data set are optimal.

\end{abstract}

\medskip
\noindent
\textit{JEL classification}: D81, D82, D86

\medskip
\noindent \textit{Keywords}: revealed preference, multidimensional screening, data-driven pricing

\clearpage
\onehalfspacing

\section{\label{SECTION ONE:  INTRODUCTION}Introduction}

A monopolist hires an analyst to design and price a lineup of products
to be sold to consumers. The monopolist possesses population-level
purchasing data, and she wishes for the analyst to incorporate this
data into his designs. In particular, the data is useful for the analyst
because it reflects information about the distribution of the consumers'
preferences. Although the analyst might himself have prior beliefs
about consumer tastes, the monopolist desires an objective analysis
that is entirely data-driven. What might the analyst infer about the
consumers' preferences from data? How can he use these inferences
to design an optimal product lineup for the monopolist? In particular,
are there product lineups that perform better than those that merely
recreate one of the choice environments in the monopolist's data?

This paper studies a general multidimensional screening problem in
which a principal makes allocations to an agent with private information.
Allocations consist of a \emph{characteristic} and a price. For example,
in the application of our model to multi-good monopoly selling, a
characteristic might be a bundle consisting of various quantities
of two or more distinct goods. Alternatively, a characteristic might
describe the quality of each feature of a multi-attribute good, as
in \citet{Mussa1978,Wilson1993,Amstrong1996,Rochet1998}. More broadly,
we interpret the multidimensional screening exercise as one in which
the set of objects to be potentially allocated to the agent is an
abstract partially-ordered set, and abstain from tailoring our analysis
to the details of any particular application.

In our model, prior to interacting with the agent, the principal observes
the joint distribution of choices made by a population of decision
makers\emph{ }from one or more sets of exogenous \emph{reference allocations.
}Because decision makers maximize their utility and the agent is a
typical member of the population, the decision makers' choices are
informative about the agent's preferences. However, the set of preferences
potentially held by the decision makers is rich. Consequently, there
are many distributions of preferences that are consistent with the
choice data, and the principal ranks mechanisms according to the expected
payoff that they \emph{guarantee }her against this set of distributions.

This paper is primarily concerned with the relationship between the
principal's optimal mechanisms and the choice environments constituent
to her data. In particular, an immediate question is the matter of
whether or not there are mechanisms that outperform those mechanisms
that merely recreate one of the choice environments in the data. If
there are, what sort of characteristics do they allocate to the agent?
What prices do they use?

In the leading specification of our model \textemdash{} which we call
the \emph{monotone environment \textemdash{} }the principal knows
only that the agent prefers better characteristics to worse ones.\footnote{Formally, the principal knows that the agent's utility function is
increasing in the partial order on the set of characteristics. For
instance, in the multi-good monopoly application, the agent e.g. prefers
more of any particular good to less of that same good.} Even in this arguably extreme case, mechanisms that re-create one
of the choice environments in her data yield predictable distributions
of choices by the agent. This feature is attractive for a principal
who faces distributional uncertainty about the agent's preferences,
as does the principal in our paper. However, when the principal's
data includes more than one choice environment, there are sometimes
mechanisms that actually outperform every mechanism in her data.\footnote{Even if the principal only observes choices from a \emph{single} choice
set, there might be mechanisms that outperform those that recreate
the choice environment in the data. This is true even in the monotone
environment. However, this is \emph{only }true if the data includes
allocations that yield a strictly negative payoff for the principal.
Our results hold in the more interesting cases in which there are
multiple choice environments in the data and every allocation yields
a positive payoff for the principal.}

To see why it is sometimes possible for the principal to find a mechanism
that outperforms the choice sets in her data, suppose for example
that the principal is a two-good monopolist facing unit demand. She
observes in her data two choice environments: first, in which good
$A$ is sold at price $p$, and second in which good $B$ is sold
at price $q$. Every member of the population in her data obeys one
of two choice patterns: the first group of consumers purchases good
$A$ but not good $B$, and the second group purchases $B$ but not
$A$. Both goods are profitable for the monopolist to sell at these
prices. In this situation, it is strictly more profitable for the
monopolist to sell \emph{both }goods than it is for her to sell only
one. To see why this is true, note that the first group of consumers
revealed that they are unwilling to purchase good $B$ at price $q$,
and similarly the second group revealed that they are unwilling to
purchase $A$ at price $p$. Accordingly, the monopolist need not
be concerned about unprofitable substitutions between the two goods,
and selling both goods is better for her than selling only one. 

As our example demonstrates, our problem is interesting to study even
when the set of agent preferences is completely unstructured. However,
the monotone environment might be viewed as a situation of extreme
uncertainty, and in some cases the principal might desire a mechanism
that is designed to accommodate some additional restrictions on the
agent's preferences. Accordingly, we allow for arbitrary \emph{rich
}sets of agent preferences, and show that various\emph{ }forms of
richness are sufficient for the optimality of various classes of mechanisms.
After developing this general optimality result, we study in detail
the following three informational environments. First, we consider
the monotone environment described above. Second, we consider the
\emph{homogeneous environment} in which the agent's preferences are
known to be homogeneous. Third, we analyze the \emph{diminishing returns}
\emph{environment,} in which the agent's utility is known to suffer
diminishing returns to quantity or quality.

\looseness=1 For reasons that we describe in detail below, we view the first of
these three environments as privileged. In accordance with this view,
we devote more attention to the monotone environment than either the
homogeneous environment or the diminishing returns environment. Nevertheless,
one unifying theme of these three special cases of our problem is
that the principal possesses some information about the relative valuations
that the agent assigns to vertically differentiated allocations, but
has no such information about horizontally differentiated allocations.
For example, consider an automobile manufacturer who sells a lineup
of vehicles to consumers. The manufacturer believes that consumer
preferences are homothetic\footnote{Recall that preferences are said to be homothetic if they admit a
homogeneous degree $1$ utility representation: i.e., a function is
homothetic if it is the monotonic transformation of a homogeneous
degree $1$ function. Some authors impose the stronger definition
that a homothetic utility function is itself homogeneous degree $1$.
We clarify that in this paper, we adopt the former definition. }, so that e.g. consumers who value safety more than performance do
so for both low- and high- performing vehicles. Suppose that in most
years, the manufacturer \emph{updates }vehicle models by increasing
the quality of each attribute of the vehicle. It is intuitive that
updating her product lineup in this way makes the vehicle unambiguously
better from the perspective of the consumer, and provided that products
are appropriately priced, the manufacturer should not necessarily
expect substitutions between vehicle types, or to the outside option. 

We formalize updates of the sort described above as \emph{update mechanisms,
}via which the firm screens the agent with allocations that are vertically
differentiated from the reference allocations in her data. Although
we describe additional features of optimal mechanisms for each of
the three environments described above, all of these mechanisms belong
to the broader family of update mechanisms.

This paper aspires to make two types of contributions. First, from
a practical perspective, our model speaks descriptively and perhaps
even prescriptively to the wide-spread exercise of ``A-B testing''
\textemdash{} along with other types of direct market research \textemdash{}
in which firms use experiments to gauge consumer reactions to new
or modified products. In particular, we hope that our observation
that the principal can sometimes do better than simply adopting the
best-performing experiment might be valuable for firms. More generally,
we imagine that our analysis might be valuable to principals who possess
choice data and want to use this data as the basis for conducting
a real-world screening exercise.

Second, this paper hopes to make a theoretical contribution by proposing
a new way to think about information in screening. In particular,
the informational environment in our paper is considerably differentiated
from not only the usual Bayesian approach in which the principal evaluates
mechanisms against a single prior, but also from other prior-free
work in which the principal evaluates mechanisms against a set\emph{
}of distributions that is \emph{specified by the analyst}. In our
model, the set of preference distributions considered possible by
the principal is exactly the set of distributions that are compatible
with her data.

What might be the value of our approach, then, from a theoretical
perspective? The lead specification of our model \textemdash{} in
which the principal imposes only minimal technical restrictions on
the agent's preferences \textemdash{} might be viewed as a novel extension
of the standard revealed preference exercise to a certain class of
mechanism design problems. To see why, note that in general, there
are many preferences that are consistent with any particular revealed
preference. In our paper, this multiplicity is resolved without an
appeal to additional exogenous information: i.e., in the monotone
environment, the principal uses \emph{only} the revealed preference
information contained in the choice data. This lies in contrast to
Bayesian approaches, in which the choice data is used to update a
subjective prior belief about the agent's preferences. Accordingly,
our paper arguably provides a ``pure'' revealed preference approach
to screening, to an extent that existing work does not.\footnote{There are a variety of alternative prior-free criteria for evaluating
mechanisms. However, unlike ad hoc criteria, the worst-case criterion
of this paper can be justified either on the basis of robustness \textemdash{}
as appears throughout the literature on prior-free mechanism design
cited below \textemdash{} or alternatively via behavioral axiomatizations,
as in e.g. \citet{Gilboa1989}. Furthermore, while one might reasonably
instead consider regret minimization with either additive or multiplicative
criteria, there are no finite-regret mechanisms for the monotone environment.
Consequently, regret-based criteria are ill-suited for our problem.}

This paper joins a growing literature that studies mechanism design
problems in which the principal has worst-case objectives $\big($\citet{Lopez-Cunat2000,Chung2007,Bergemann2008,Bergemann2011,Chassang2013,Frankel2014,Garrett2014,Carroll2015,Carroll2017,Madarasz2017,Auster2018,Antic2014,Brooks2017,Marku2017,Toikka2017,Rosenthal2018b,Rosenthal2018a}$\big)$.
One goal of this literature is to identify simple mechanisms that
perform well in the face of one or more dimensions of uncertainty
about the environment, and provide foundations for these mechanisms
by identifying domains in which they are worst-case optimal. We take
up this goal, and do so in an environment in which the principal's
beliefs are naturally founded in choice data.

Several papers that belong to a partially overlapping body of work
identify simple optimal \textemdash{} or approximately optimal \textemdash{}
mechanisms for multidimensional screening. For example, \citet{Carroll2017}
shows that if the agent's utility is additively separable and the
principal knows the marginal distributions of each component of his
preferences but not the joint distribution, it is worst-case optimal
to screen the agent separately along each dimension of his private
information. In particular, this general separation result yields
a ``no-bundling'' result for multi-product monopolists. Elsewhere,
there is a literature studying approximately optimal mechanisms for
selling multiple indivisible goods: recently published work develops
revenue bounds for simple selling mechanisms $\big($\citet{Hart2017}$\big)$,
and related work by other authors does so when the buyer has sub-additive
utility $\big($\citet{Rubinstein:2015:SMS:2764468.2764510}$\big)$.

Finally, this paper complements existing work that studies data-driven
mechanism design $\big($\citet{Braverman2015}$\big)$, and more
broadly various forms of learning by principals $\big($\citet*{Segal2003,Caillaud2005,Brooks2013,Cole2014,Morgenstern2015,Chawla2017}$\big)$.
In particular, \citet{Braverman2015} study the usefulness of large
data sets in reducing adverse selection in capitation schemes. Aside
from differences in setting, one important distinction between the
authors' work and our own lies with our consideration of population-level
data. This is not merely a technical distinction: while inference
is difficult in both environments, the cited work emphasizes finite
sample issues which do not arise in our asymptotic framework. Less
closely related is applied work that studies the identification of
parametric models which allow for both complementarity between goods
and correlated tastes $\big($\citet{Gentzkow2007}$\big)$, and also
work that considers stochastic revealed preference $\ \big($\citet{Kitamura2018}$\big)$.

The paper is organized as follows. In section \ref{SECTION TWO: MODEL},
we describe the model in full detail. Section \ref{SECTION 3:  EXAMPLES}
provides examples. In section \ref{SECTION FOUR:  ANALYSIS}, we develop
general tools to analyze our problem. In section \ref{SECTION: THE MONOTONE ENVIRONMENT},
we study the monotone environment in detail. Section \ref{SECTION: UPDATE MECHANISMS}
treats the homogeneous and diminishing returns environments. Finally,
we conclude in section \ref{SECTION SIX:  DISCUSSION}. Proofs with
content of interest are mostly given in the body of the paper, while
purely technical material is presented in the appendix that follows.

\section{\label{SECTION TWO: MODEL}Model }

\emph{Allocations $(x,p)\in X\times\mathbb{R}_{+}$ }consist of \emph{characteristics}
$x$ and non-negative \emph{prices} $p$. The set of characteristics
$(X,\leq)$ is a complete lattice.\footnote{Recall that a complete lattice is a partially ordered set $(X,\leq)$
with the property that every subset of $X$ has both a supremum and
an infimum. Elements $x,y\in X$ are said to be comparable if $x\leq y$
or $y\leq x$. If neither relation holds, $x$ and $y$ are said to
be incomparable. Our model is most interesting to study when $X$
includes incomparable elements. We give $X$ the order-interval topology
and the Borel sigma algebra. } We label as $0$ the minimal element of $X$, and interpret the allocation
$(0,0)$ loosely as the agent's outside option. Finally, we call comparable
characteristics\emph{ vertically differentiated}, incomparable characteristics
\emph{horizontally differentiated, }and say that allocation $(x,p)$
\emph{dominates }$(y,q)$ if $x\geq y$ and $p\leq q$. 

\subsection{The agent's preference}

The agent's payoff from allocation $(x,p)$ is as follows, for $u:X\to\mathbb{R}_{+}$:
\[
u(x)-p.
\]

\begin{assumption}
\label{Assumption agent 1:  monotonicity}(Monotonicity) The agent's
utility function $u$ is weakly increasing, upper semicontinuous,
and satisfies $u(0)=0$. 
\end{assumption}
\noindent We call $u$ the agent's \emph{type}. The agent's type
belongs to some set of \emph{feasible }types $U$\footnote{We give $U$ the sup-norm topology and the Borel sigma algebra.},
the identity of which is known to the principal.

\subsection{Mechanisms}

We restrict attention to direct mechanisms, as justified by the revelation
principle.\emph{ }Accordingly, \emph{mechanisms} $M=(y,q)$ consist
of a measurable assignment $y:U\to X$ of characteristics and a measurable
assignment $q:U\to\mathbb{R}_{+}$ of transfers to agent types $u$.
The agent's outside option yields utility zero, and mechanisms are
\emph{incentive compatible} and \emph{individually rational:
\begin{align*}
u\big(y(u)\big)-q(u) & \geq u\big(y(\widehat{u})\big)-q(\widehat{u})\quad\forall u,\widehat{u}\in U\\
u\big(y(u)\big)-q(u) & \geq0\quad\forall u\in U.
\end{align*}
}In places, given a mechanism $M=(y,q)$, we use the notation $(x,p)\in M$
to indicate that $(x,p)=\big(y(u),q(u)\big)$ for some feasible type
$u$.\emph{ }

\subsection{Information}

The principal interacts with only a single agent. However, she observes
choice data for a continuum \emph{population} of anonymous decision
makers with idiosyncratic preferences. Formally, let $\mathcal{B}_{1},...,\mathcal{B}_{K}\subset X\times\mathbb{R}_{+}$
be exogenously-specified sets of allocations, with $1\leq K<\infty$.
Each set $\mathcal{B}_{k}$ is itself finite, includes the outside
option $(0,0)$, and at least one distinct allocation $(x,p)$. Define
as follows: 
\begin{align*}
\mathcal{B} & :=\mathcal{B}_{1}\times...\times\mathcal{B}_{K}\\
X_{0} & :=\big\{ x\in X\vert(x,p)\in\mathcal{B}_{1}\cup...\cup\mathcal{B}_{K}\big\}.
\end{align*}
The principal observes the distribution $\mu_{0}\in\Delta(\mathcal{B})$
of choices by the population of decision makers.\footnote{We write $\Delta(\mathcal{B})$ for the set of (discrete) probability
distributions over $\mathcal{B}$, and $\Delta(U)$ for the set of
Borel probability distributions over $U$.} The decision makers' choices are informative about their preferences,
because each decision maker maximizes his utility. Just as the agent's
preferences belong to $U$, so too does each decision maker's preference.
We use the notation $b_{k}(u)$ for the choice by $u$ from choice
set $\mathcal{B}_{k}$, and $b(u)$ for the corresponding list of
choices $\big(b_{1}(u),...,b_{K}(u)\big)$.\footnote{We assume that ties are broken uniformly in the principal's data $\mathcal{B}$:
i.e., every feasible type $u$ breaks ties according to some hierarchy
on the set of reference characteristics $X_{0}$ that is independent
of prices. For example, if $u(x)-p=u(y)-q$ and $u'(x)-p'=u'(y)-q'$,
then ties are resolved in favor of $(x,p)$ by $u$ if and only if
ties are resolved in favor of $(x,p')$ by $u'$.} For each $b\in\mathcal{B}$, define as follows:
\begin{align*}
U(b) & :=\big\{ u\in U\vert b(u)=b\big\}.
\end{align*}
The set $U(b)$ is the set of types that choose $b$ from $\mathcal{B}$,
and collectively these sets partition $U$. We will periodically refer
to these sets $U(b)$ as \emph{cells }of agent types. Define as follows:
\[
\Delta_{0}:=\big\{\mu\in\Delta(U)\vert\mu\big(U(b)\big)=\mu_{0}(b)\;\forall b\in\mathcal{B}\big\}.
\]
The agent is representative of the population of decision makers,
in the sense that the distribution of his preferences is identical
to the population distribution of preferences. Consequently, because
$\Delta_{0}$ is the set of distributions that rationalize the choice
data $\mu_{0}$, it is also the set of potential distributions of
the agent's type $u$. 
\begin{assumption}
\label{Assumption agent 2:  consistency}(Consistency) The set $\Delta_{0}$
is non-empty. 
\end{assumption}
\noindent Consistency should be viewed as a joint restriction to
$U$ and $\mu_{0}$. In particular, because we require monotonicity,
consistency rules out distributions $\mu_{0}$ that assign positive
probability to dominated alternatives. One natural objection is thus
that we are imposing restrictions on data $\mu_{0}$. However, we
interpret $\mu_{0}$ as a population-level statistic, and if the principal's
interpretation of the data requires the assignment of positive probability
at the population level to dominated alternatives, then it seems plausible
that her model might be misspecified. 

\subsection{The principal's preferences}

The principal's costs for characteristic $x$ are given by $c:X\to\mathbb{R}_{+}$,
where $c$ is weakly increasing. The principal's payoff from allocation
$(x,p)$ is as follows:
\[
\pi(x,p)=p-c(x).
\]
Given mechanism $M$ and agent type distribution $\mu\in\Delta(U)$,
the principal's payoff is as follows: 
\[
\pi(M\vert\mu):=\int_{U}\pi\big(y(u),q(u)\big)\D\mu.
\]
The set $\Delta_{0}$ generically contains multiple distributions,
and the principal does not assign primacy to any one of these distributions.
Instead, she evaluates mechanisms $M$ by their worst-case performance
against the entire set of distributions that are compatible with the
choice data $\mu_{0}:$
\[
\pi(M):=\underset{\mu\in\Delta_{0}}{\inf}\,\pi(M\vert\mu).
\]
We study the problem of identifying mechanisms that maximize the principal's
\emph{guarantee }$\pi(M)$.

\section{\label{SECTION 3:  EXAMPLES}Examples and counterexamples}

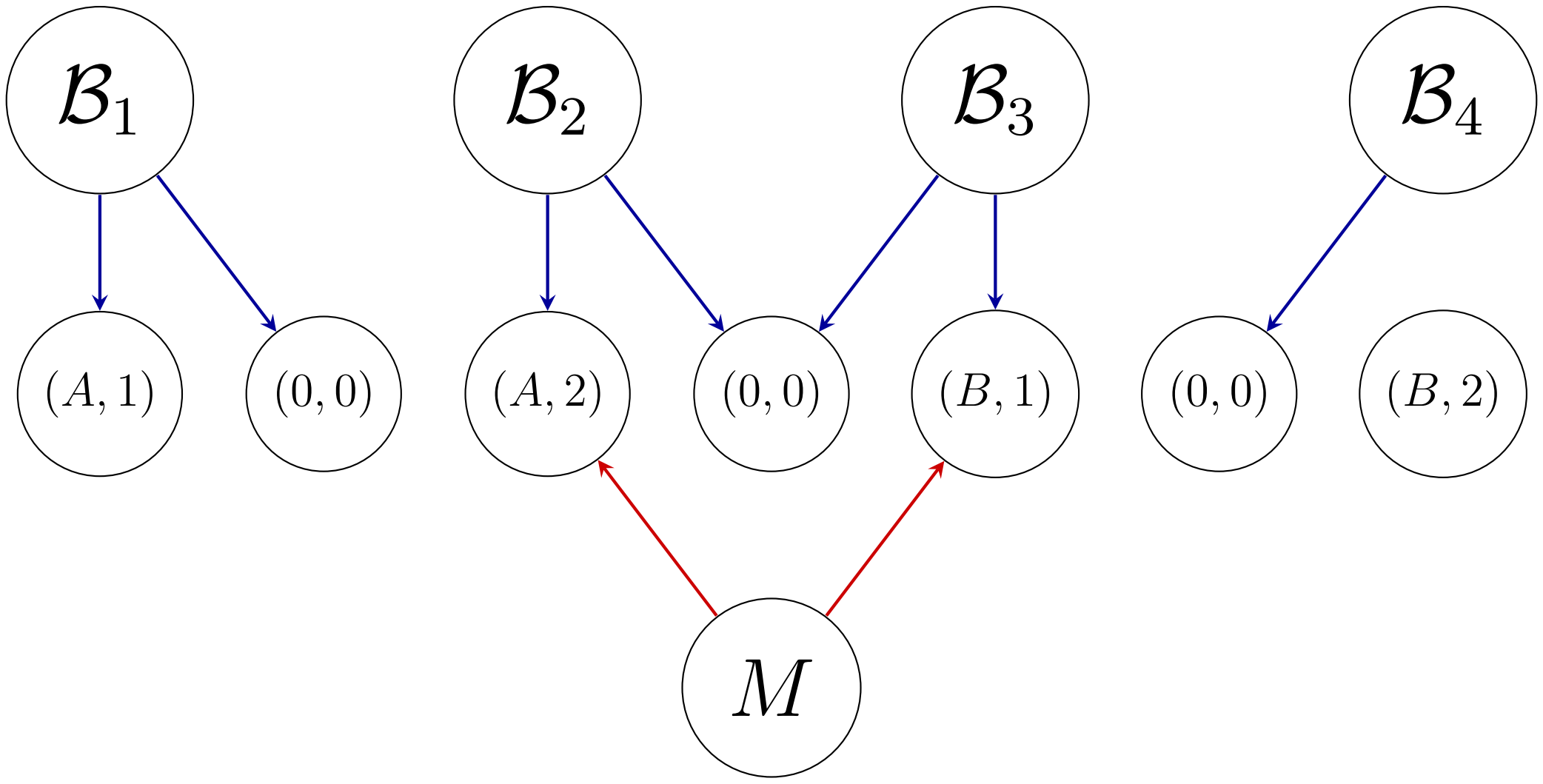
\begin{figure}

\begin{centering}
\tikzstyle{type} = [scale=1.75,circle,text centered,draw=black] 
\tikzstyle{allo} = [scale=1,circle,text centered,draw=black] 
\tikzstyle{arrowred} = [thick,->,>=stealth,color=red] 
\tikzstyle{arrowblue} = [thick,->,>=stealth,color=blue] 
\usetikzlibrary{positioning}

\begin{center}
\begin{tikzpicture}[node distance=2cm]  

\node (a0) [allo] 			   {$(0,0)$}; 
\node (a1) [allo,left of=a0]   {$(A,2)$}; 
\node (a2) [allo,left of=a1]   {$(0,0)$}; 
\node (a3) [allo,left of=a2]   {$(A,1)$}; 
\node (a4) [allo,right of=a0]  {$(B,1)$}; 
\node (a5) [allo,right of=a4]  {$(0,0)$}; 
\node (a6) [allo,right of=a5]  {$(B,2)$};

\node (e1)  [type,above of=a3,yshift=-.5cm]  {$\mathcal{B}_1$}; 
\node (e2)  [type,above of=a1,yshift=-0.5cm] {$\mathcal{B}_2$}; 
\node (e3)  [type,above of=a4,yshift=-0.5cm] {$\mathcal{B}_3$};   
\node (e4)  [type,above of=a6,yshift=-0.5cm] {$\mathcal{B}_4$}; 
\node (e5)  [type,below of=a0,yshift=0.5cm] {$M$};

\draw [arrowblue] (e1) -- (a2);
\draw [arrowblue] (e1) -- (a3);

\draw [arrowblue] (e2) -- (a0);
\draw [arrowblue] (e2) -- (a1);

\draw [arrowblue] (e3) -- (a0);
\draw [arrowblue] (e3) -- (a4);

\draw [arrowblue] (e4) -- (a5);

\draw [arrowred] (e5) -- (a1); 
\draw [arrowred] (e5) -- (a4);
\end{tikzpicture}
\end{center}
\end{centering}

\caption{\label{Figure:  Example 1}The four choice sets in example \ref{Example 1},
labeled $\mathcal{B}_{1},...,\mathcal{B}_{4}$, and mechanism $M$.}
\end{figure}

This section provides three examples, and its purpose is two-fold.
First, we illustrate the informational environment studied in our
paper in simple settings. Second, we consider and reject a series
of conjectures about properties that the optimal mechanism might have.
Suppose that the set of feasible types $U$ is as follows:
\[
U=\big\{ u:X\to\mathbb{R}_{+}\vert u\text{ is increasing, upper semicontinuous, and }u(0)=0\big\}.
\]
Given that the principal only knows that the agent's preferences are
consistent with the order $\geq$, it seems natural to expect that
the principal might not be able to do better than recreating one of
the choice environments in her data set. In general, however, this
turns out not to be the case.
\begin{example}
\emph{\label{Example 1}The principal observes each member of the
population's preferred alternative from each of the four following
choice sets: }
\begin{enumerate}
\item purchase good $A$ for a price of $1$, or pay nothing and receive
nothing;
\item purchase good $A$ for a price of $2$, or pay nothing and receive
nothing;
\item purchase good $B$ for a price of $1$, or pay nothing and receive
nothing;
\item purchase good $B$ for a price of $2$, or pay nothing and receive
nothing. 
\end{enumerate}
\emph{The principal observes that every member of the population chooses
one of two distinct choice patterns. One half of the population purchases
good $A$ at both prices, but does not purchase good $B$ at either
price. The other half of the population purchases good $B$ only at
the lower price, and does not purchase good $A$ at either price.
Production of both goods is free, and thus the principal's objective
reduces to revenue maximization. }
\end{example}
In example \ref{Example 1}, one half of the population is willing
to pay at least $2$ for good $A$, but unwilling to pay $1$ for
good $B$. The other half of the population is willing to pay between
$1$ and $2$ for good $B$, but unwilling to pay $1$ for good $A$.
Consider the mechanism $M$ that provides the agent with the following
choices:
\begin{itemize}
\item purchase good $A$ for a price of $2$; 
\item purchase good $B$ for a price of $1$; 
\item pay nothing and receive nothing. 
\end{itemize}
The mechanism $M$ sells the first good for a price of $2$ and the
second good for a price of $1$. See figure \ref{Figure:  Example 1}
for illustration.

\begin{rem}
\label{Remark 1}In example \ref{Example 1}, the principal's worst-case
payoff from selling the first good for a price of $2$ and the second
good for a price of $1$ exceeds her payoff from any mechanism that
corresponds directly to one of the four choice sets in her data. 
\end{rem}
\begin{proof}
Given the choice data, it is straightforward to see that $M$ guarantees
the principal a payoff at least $\nicefrac{3}{2}$. The largest payoff
from a mechanism that corresponds to one of the data sets is given
by selling the first good for a price of $2$. Because the agent is
willing to purchase the first good at a price of $2$ with probability
$\nicefrac{1}{2}$, this mechanism guarantees the principal a payoff
of $1$. 
\end{proof}
Although we have deliberately chosen the example to be as simple as
possible, we nevertheless see that it is not in general optimal for
the principal to recreate one of the choice environments in her data.
Here, we see that when the principal observes the population make
multiple choices, she sometimes gains information that helps her to
predict how the agent will respond to choices that are more complicated
than those in her data.

We have just seen that the conjecture that optimal mechanisms recreate
one of the choice environments in the principal's data is false. But
what about the weaker conjecture that they should at least use the
same prices as in the data? This too turns out to be false. To see
why, consider the following counterexample:
\begin{example}
\emph{\label{Example 2}The principal observes each member of the
population's preferred alternative from each of the two following
choice sets: 
\begin{align*}
\mathcal{B}_{1} & =\big\{(A,p),(B,1),(0,0)\big\}\\
\mathcal{B}_{2} & =\big\{(B,2),(0,0)\big\}.
\end{align*}
The principal observes that every member of the population purchases
good $A$ at price $p$ and good $B$ at price $2$. Production of
both goods is free, and thus the principal's objective reduces to
revenue maximization.}
\end{example}
\begin{rem}
\label{Remark 2}In example \ref{Example 2}, if the price $p$ in
the principal's data is strictly larger than $1$, then it is optimal
to sell only good $A$, for price $p+1$.
\end{rem}
\begin{proof}
With certainty, the agent's utility function $u$ satisfies the following
inequalities:
\begin{align*}
u(A)-p & \geq u(B)-1\\
u(B)-2 & \geq0.
\end{align*}
 Combining these two inequalities yields the following: 
\[
u(A)\geq p+1.
\]
Accordingly, while it is certainly individually rational to assign
the agent the allocation $(A,p+1)$, it is not necessarily individually
rational to assign the agent $A$ at any price larger than $p+1$.
Similarly, it is certainly individually rational to assign the agent
the allocation $(B,2)$, but not so for any price larger than $2$.
Because the goods are costless to produce, it is thus better for the
monopolist to sell $A$ if she sells only one of the two goods. Moreover,
because \emph{every }consumer in the population is willing to purchase
good $A$, the monopolist does not benefit from screening the agent
with multiple allocations.
\end{proof}
Finally, we consider the conjecture that optimal mechanisms at least
uses the same \emph{number }(or fewer) of allocations as the choice
sets in her data. Just as above, this does not hold:
\begin{example}
\emph{\label{Example 3}The principal observes each member of the
population's preferred alternative from each of the three following
choice sets:}
\begin{enumerate}
\item purchase good $A$ for a price of $1$, good $B$ for a price of $0$,
or pay nothing and receive nothing;
\item purchase good $C$ for a price of $2$, or pay nothing and receive
nothing;
\item purchase good $B$ for a price of $1$, good $D$ for a price of $0$,
or pay nothing and receive nothing.
\end{enumerate}
\emph{The principal observes that every member of the population chooses
one of two distinct choice patterns. One half of the population purchases
good $A$ for a price of $1$, good $C$ for a price of $2$, and
good $D$ for a price of $0$. The other half of the population purchases
good $B$ at a price of $0$, the outside option, and good $B$ for
a price of $1$. Production of both goods is free, and thus the principal's
objective reduces to revenue maximization.}
\end{example}
\begin{rem}
The optimal mechanism sells good $A$ for a price of $2$, good $C$
for a price of $2$, and good $B$ for a price of $1$.
\end{rem}
Why more allocations than choice patterns? The presence of $(A,2)$
serves to ensure that the first group does not choose $(B,1)$, while
the presence of $(C,2)$ serves to ensure that the first group does
not choose the outside option. Neither objective can be accomplished
with only one good offered at price $2$. 

\section{\label{SECTION FOUR:  ANALYSIS}Analysis}

Our formal analysis is organized as follows. First, we propose a class
of richness criteria. Second, we show how these criteria are sufficient
for the optimality of corresponding classes of mechanisms. Third,
we show how various natural restrictions on the agent's preferences
lead to certain forms of richness, which in turn yields the optimality
of certain types of mechanisms. Although our optimality result is
more general, we emphasize the study of environments in which the
principal is uncertain about how the agent values horizontally differentiated
characteristics, but might have some information about how he values
vertically differentiated characteristics. 

\subsection{Richness}

\begin{figure}[h]
\begin{centering}

\scalebox{0.66}{\input{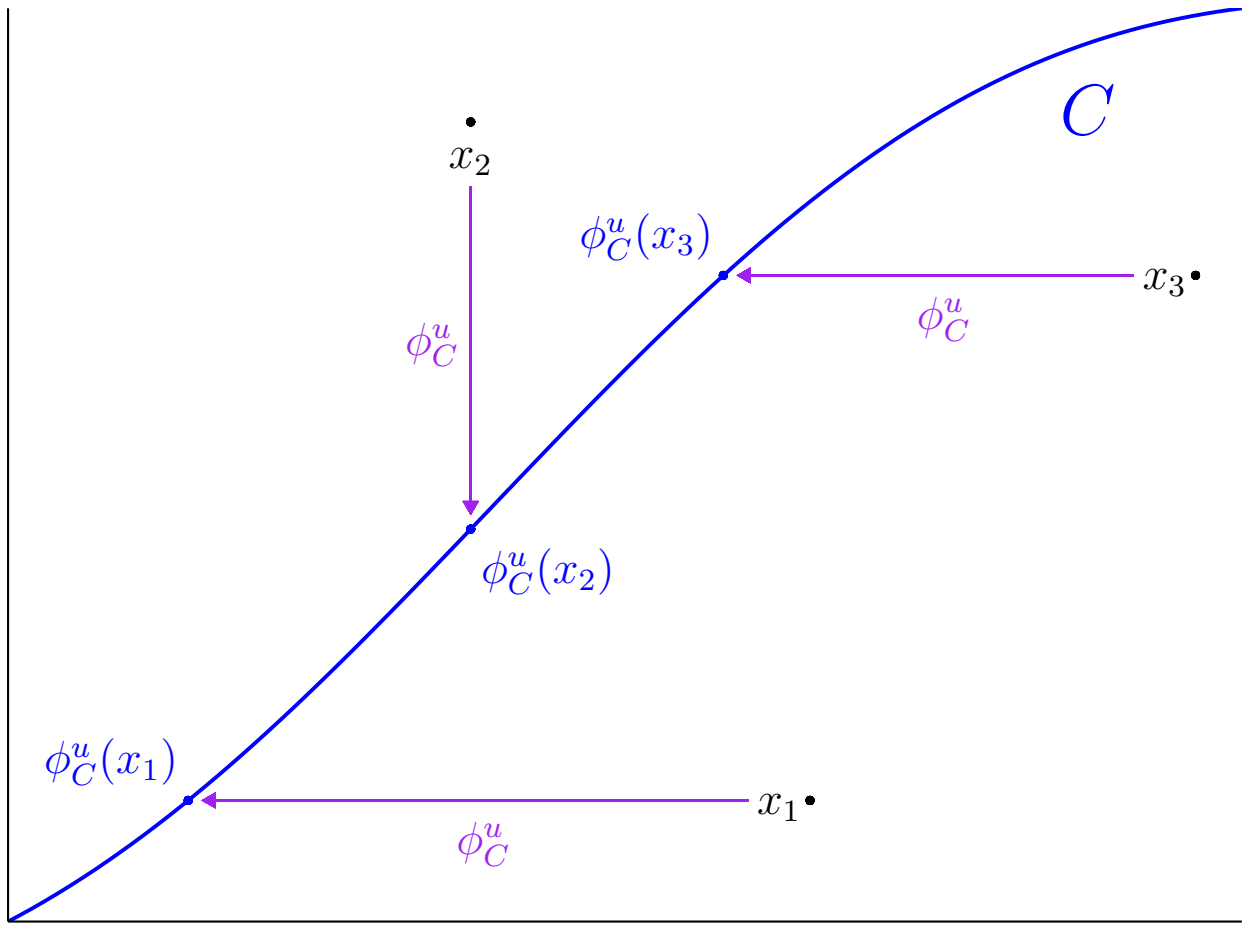}}

\end{centering}

\caption{\label{Figure: reduction}The reduction $\phi_{C}^{u}$ onto $C$
with respect to arbitrary utility function $u$.}
\end{figure}

\begin{defn}
\label{Definition: reduction}Given a closed set of characteristics
$C$ that includes every reference allocation and a feasible type
$u$, define the \emph{reduction $\phi_{C}^{u}:X\to C$ }as follows\emph{:
\[
\phi_{C}^{u}(x):=\arg\max\,\big\{ u(y)\vert y\leq x\text{,\ensuremath{y\in C}}\big\}.
\]
}
\end{defn}
The reduction $\phi_{C}^{u}$ maps characteristics $x$ into the best
characteristic $\phi_{C}^{u}(x)$ in $C$ that is smaller than $x$
itself, as weighted by the utility function $u$, with ties broken
arbitrarily. See figure \ref{Figure: reduction} for illustration.
We use the reduction maps to construct families of agent types, which
play a central role in our analysis.
\begin{defn}
\label{Definition: dual type}Given a closed set of characteristics
$C$ that includes every reference allocation and a \emph{parent type}
$u$, define the \emph{dual type} $u_{C}:X\to\mathbb{R}_{+}$ as follows:
\[
u_{C}(x):=u\big(\phi_{C}^{u}(x)\big).
\]
\end{defn}
The dual type evaluates each characteristic $x$ as if it were the
reduction of $x$ onto $C$. Importantly, the parent type and the
dual type assign the same utility to each characteristic in $C$.
These preferences might be viewed as a generalization of Leontief
utility: 
\begin{example*}
\emph{Suppose that $X=\mathbb{R}_{+}^{2}$. Consider the following
utility functions $u,u_{C}:X\to\mathbb{R}^{+}:$
\begin{align*}
u\big((x,y)\big) & =\frac{1}{2}(x+y)\\
u_{C}\big((x,y)\big) & =\min\{x,y\}.
\end{align*}
The Leontief preference $u_{C}$ is the dual type to the linear preference
$u$, with respect to the set of characteristics $C=\big\{(x,y)\in X\times X\vert x=y\big\}.$ }
\end{example*}
We introduce the following richness criterion, which classifies the
set of feasible types $U$ according to whether or not it is sufficiently
large to include all of the dual types against a given set of characteristics
$C$. 
\begin{defn}
\label{Definition: richness}Given a closed set of characteristics
$C$ that includes every reference allocation, the set of feasible
types $U$ is $C-$rich if the dual type $u_{C}$ is feasible for
each feasible type $u$.
\end{defn}
Our presentation of richness as a criterion rather than an assumption
is deliberate. Rather than assuming richness directly, we show later
how various forms of richness are embedded in more natural restrictions
on the set of types that the principal considers feasible. Nevertheless,
$C-$richness leads to the optimality of the following class of mechanisms: 
\begin{defn}
\label{Definition: C mechanism}Mechanism $M=(y,q)$ is a \emph{$C-$mechanism}
if $y(u)\in C$ for all feasible types $u$. 
\end{defn}
The presence of the dual types in the type space is sufficient for
the optimality of $C$ mechanisms, for three reasons. First, the dual
type $u_{C}$ evaluates each characteristic $x$ as if it were instead
its reduction $\phi_{C}^{u}(x)$ onto $C$. Because the principal's
costs are increasing, it is wasteful to allocate to the dual type
any characteristic outside of $C$. Thus, it is without loss of generality
to restrict our search for optimal mechanisms to those that allocate
to every dual type some characteristic in $C$. 

Second, the parent type $u$ and the dual type $u_{C}$ derive the
same utility for every characteristic in $C$. Consequently, if $M$
is a $C-$mechanism, then the allocation $\big(y(u_{C}),q(u_{C})\big)$
assigned to the dual type $u_{C}$ is individually rational and incentive
compatible for the parent type $u$. 

Third, that principal can not distinguish between the the parent type
$u$ and the dual type $u_{C}$. To see why, note simply that if $C\supset X_{0}$,
then $u(x)=u_{C}(x)$ for each characteristic $x\in X_{0}$. Thus,
the parent type and the dual type behave identically in the principal's
data. We proceed now to the formalization of these arguments. 

\subsection{Optimal mechanisms}

Suppose that $U$ is $C$-rich for some closed set of characteristics
$C$ that includes every reference allocation. Given an arbitrary
mechanism $M$, we modify $M$ into a $C$-mechanism $M_{C}$ that
guarantees the principal a larger payoff. This establishes the optimality
of $C$-mechanisms, up to the existence of an optimal mechanism. 

Our construction might be viewed as a two-step exercise. First, given
an arbitrary feasible type, we modify the characteristics allocated
to its dual type by reducing these characteristics onto the set $C$.
By design, this reduction leaves the dual type agent indifferent,
every other type of agent worse off, and the principal better off.
Consequently, in addition to providing the principal with a higher
payoff, these modified allocations are both individually rational
and incentive compatible for the dual type agent. 

\begin{figure}[t]
\begin{centering}

\tikzstyle{type} = [scale=1,circle,text centered,draw=black,minimum width=1.5cm]  
\tikzstyle{allo} = [scale=1,circle,text centered,draw=black,minimum width=1.5cm]  
\tikzstyle{arrowred} = [thick,->,>=stealth,color=red]  
\tikzstyle{arrowblue} = [thick,->,>=stealth,color=blue] 
\tikzstyle{arrowpurple} = [thick,->,>=stealth,color=purple]
\begin{tikzpicture}[node distance=2cm]  
\node (e2b) [allo,align=center] {$y_C(u_C)$\\$q_C(u_C)$}; 
\node (e2a) [allo,left of=e2b,xshift=-2cm,align=center] {$y(u_C)$\\$q(u_C)$}; 
\node (e1a) [allo,right  of=e2b,xshift=2cm,align=center] {$y(u)$\\$q(u)$}; 
\node (e1)  [type,above of=e1a,yshift=2cm] {$u$};  
\node (e2)  [type,above of=e2a,yshift=2cm] {$u_C$};  
\draw [arrowred] (e2) -- node [left] {$M$} (e2a); 
\draw [arrowpurple] (e2a) -- node [above] {$\phi^u_C$} (e2b); 
\draw [arrowred] (e1) -- node [right] {$M$} (e1a); 
\draw [arrowblue] (e1) -- node [left,xshift=-0.5cm] {$M_C$} (e2b); 
\draw [arrowblue] (e2) -- node [right,xshift=0.5cm] {$M_C$} (e2b);
\end{tikzpicture}

\end{centering}

\caption{\label{Figure:  Truncation} Construction of the truncated mechanism
$M_{C}$. }
\end{figure}
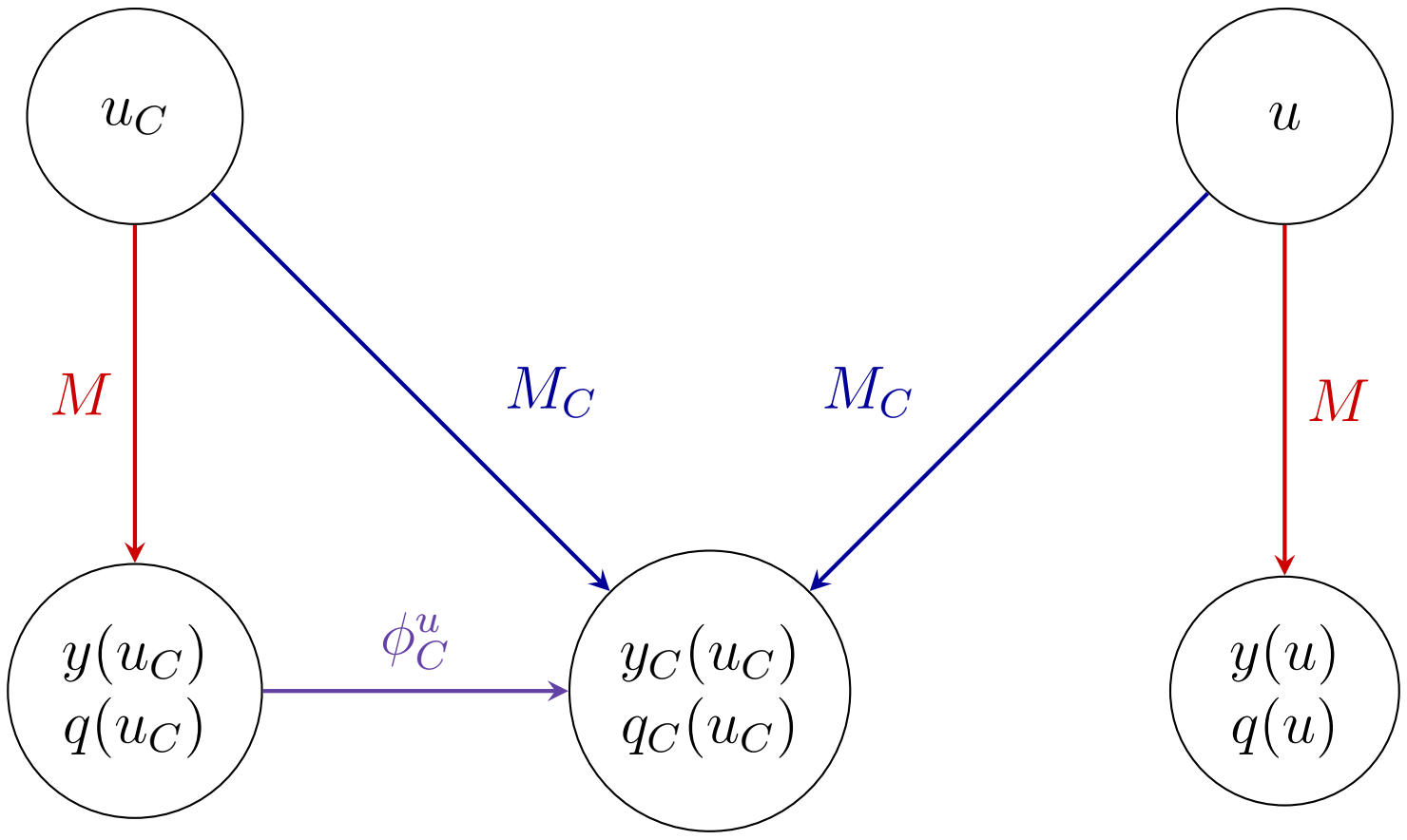

In the second step, we show that it is individually rational and incentive
compatible to assign these modified allocations to the parent type
agent. Because the parent type and dual type belong to the same cell
of agent types, this is sufficient to establish that the modified
mechanism guarantees the principal a better payoff than the original
mechanism. Formally, define the \emph{truncation }$M_{C}=(y_{C},q_{C})$
of $M$ as follows:
\begin{align*}
y_{C}(u) & :=\phi_{C}^{u}\big(y(u_{C})\big)\\
q_{C}(u) & :=q(u_{C}).
\end{align*}
See figure \ref{Figure:  Truncation} for an illustration of this
construction.

\begin{lem}
\label{Lemma 1: improvement}If the set of feasible types $U$ is
$C-$rich for some closed set of characteristics $C$ that includes
every reference allocation, then the truncation $M_{C}$ of $M$ is
incentive compatible and individually rational.
\end{lem}
\begin{proof}
The proof has two parts. First, we show that $M_{C}$ is incentive
compatible and individually rational on the restriction of $U$ to
$U_{C}$. That is, we show that the following:
\begin{align*}
u\big(y(u)\big)-q(u) & \geq u\big(y(\widehat{u})\big)-q(\widehat{u})\quad\forall u,\widehat{u}\in U_{C}\\
u\big(y(u)\big)-q(u) & \geq0\quad\forall u\in U_{C}.
\end{align*}
Second, we extend this argument to all of $U$. Proceeding, let $u\in U$.
By construction, we have:
\begin{align}
u_{C}\big(y_{C}(u_{C})\big) & =u_{C}\big(y(u_{C})\big).\label{lemma 1 ineq 1}
\end{align}
Moreover, because $(u_{C})_{C}=u_{C}$, we have:
\begin{equation}
q_{C}(u_{C})=q(u_{C}).\label{lemma 1 ineq 2}
\end{equation}
In words, equalities \ref{lemma 1 ineq 1} and \ref{lemma 1 ineq 2}
establish respectively that the agent with type $u_{C}$ is indifferent
between the characteristics assigned him under the mechanisms $M$
and $M_{C}$, and also that his transfer to the principal is the same.
It follows immediately that $M_{C}$ is individually rational for
$u_{C}$. Furthermore, by construction we have $y_{C}(\widehat{u})\leq y\big(\widehat{u}\big)$
for each $\widehat{u}\in U_{C}$. In turn, monotonicity yields:
\begin{equation}
u_{C}\big(y_{C}(\widehat{u})\big)\leq u_{C}\big(y(\widehat{u})\big).\label{lemma 1 ineq 3}
\end{equation}
Combining \ref{lemma 1 ineq 1} and \ref{lemma 1 ineq 3} yields:
\begin{equation}
u_{C}\big(y(u_{C})\big)-u_{C}\big(y(\widehat{u})\big)\leq u_{C}\big(y_{C}(u)\big)-u\big(y(\widehat{u})\big).\label{lemma 1 ineq 4}
\end{equation}
Inequalities \ref{lemma 1 ineq 2} and \ref{lemma 1 ineq 4} establish
that $M_{C}$ is incentive compatible for $u_{C}$. Because we chose
$u$ arbitrarily, this establishes that $M_{C}$ is individually rational
and incentive compatible on $U_{C}$. To see why this extends to all
of $U$, recall that $M_{C}$ assigns the same allocation to $u$
as to $u_{C}$:
\begin{align}
y_{C}(u) & =y_{C}(u_{C})\label{lemma 1 ineq 5}\\
q_{C}(u) & =q(u_{C}).\label{lemma 1 ineq 6}
\end{align}
Moreover, because $y_{C}(u_{C})\in C$, \ref{lemma 1 ineq 5} and
our definition of $u_{C}$ jointly yield the following:
\begin{equation}
u\big(y_{C}(u)\big)=u_{C}\big(y_{C}(u_{C})\big).\label{lemma 1 ineq 7}
\end{equation}
Equalities \ref{lemma 1 ineq 6} and \ref{lemma 1 ineq 7} establish
that $M_{C}$ is individually rational and incentive compatible for
$u$. Because we chose $u$ arbitrarily, this establishes that $M_{C}$
is individually rational and incentive compatible on $U$. This completes
the proof. 
\end{proof}
As we have alluded to above, lemma \ref{Lemma 1: improvement} itself
comes close to establishing that the truncated mechanism $M_{C}$
provides a larger guarantee than the original mechanism $M$. To see
why, note that the truncated allocation $y_{C}(u_{C})$ is less in
every component than $y(u_{C})$. Because costs are increasing and
transfers to the principal are identical, the former allocation yields
the principal a higher payoff. Moreover, the allocation intended for
$u_{C}$ is also individually rational and incentive compatible for
$u$. Accordingly, in light of the fact that $u$ and $u_{C}$ belong
to the same cell $U(b)$ of agent types, the principal might as well
allocate the two agent types the same allocation. 
\begin{thm}
\label{Theorem 1: improvement}Suppose that the set of feasible types
$U$ is $C-$rich for some closed set of characteristics $C$ that
includes every reference allocation. Given any mechanism $M$, the
truncation $M_{C}$ of $M$ yields a better guarantee than $M$:
\[
\pi(M)\leq\pi(M_{C}).
\]
\end{thm}
\begin{proof}
It will be technically convenient to restrict our attention to discrete
type distributions, as justified by lemma \ref{Lemma: discrete type distributions},
presented in the appendix. Our proof approach is to take an arbitrary
discrete type distribution $\mu_{C}\in\Delta_{0}$, and construct
a (potentially distinct) discrete type distribution $\mu\in\Delta_{0}$
such that:
\[
\pi(M\vert\mu)\leq\pi(M_{C}\vert\mu_{C}).
\]
Because we do so for an arbitrary distribution $\mu_{C}\in\Delta_{0}$,
in doing so we establish the following inequality, as desired:
\[
\pi(M)\leq\pi(M_{C})
\]
Accordingly, let $\mu_{C}\in\Delta_{0}$ have finite support. For
each $u$ in the support of $\mu_{C}$, let $\mu$ be the distribution
that satisfies the following equality: 
\[
\mu(u_{C})=\mu_{C}(u).
\]
In words, $\mu$ assigns the same probability to the dual type $u_{C}$
as $\mu_{C}$ does to $u$. In light of our hypothesis that $C\supset X_{0}$,
we have that $u(x)=u_{C}(x)$ for all $x\in X_{0}$. In turn, our
assumption of uniform tie-breaking implies that there exists $b\in\mathcal{B}$
such that $u,u_{C}\in U(b)$. Accordingly, we have $\mu\in\Delta_{0}$.
Moreover, for each $u\in U$ we have the following inequality, by
construction:
\[
\pi\big(y(u_{C}),q(u_{C})\big)\leq\pi\big(y_{C}(u),q_{C}(u)\big).
\]
Consequently, we have the following:
\[
\pi(M\vert\mu)\leq\pi(M_{C}\vert\mu_{C}).
\]
Because $\mu_{C}$ was chosen arbitrarily, this is sufficient to establish
$\pi(M)\leq\pi(M_{C})$, as desired.
\end{proof}
Theorem \ref{Theorem 1: improvement} establishes the optimality of
$C-$mechanisms, up to the existence of an optimal mechanism. For
the sake of completeness, we include an existence proof in the appendix,
under the additional hypotheses that the set of characteristics $X$
is finite and the set of feasible types $U$ is compact.

\section{\label{SECTION: THE MONOTONE ENVIRONMENT}The monotone environment}

In this section, we formalize the intuitive result that if the principal
has no information about the agent's preferences outside of monotonicity,
then it is optimal to only offer allocations that coincide with the
reference allocations in the principal's data set. First, define as
follows:
\begin{align*}
U_{0}: & =\big\{ u:X\to\mathbb{R}_{+}\vert u(0)=0,u\text{ is upper semicontinuous and increasing\ensuremath{\big\}}.}
\end{align*}
We refer to the situation in which the set of feasible types $U$
is equal to $U_{0}$ as the \emph{monotone environment. }Knowledge
that the agent's type belongs to $U_{0}$ reflects only the knowledge
that the agent prefers larger characteristics to smaller ones: e.g.,
that better products are weakly preferred to worse products. 

\subsection{\label{Subsection: characteristics}Characteristics}

Given the paucity of information suffered by the principal in the
monotone environment, the following result follows naturally:
\begin{prop}
\label{Proposition: U0 rich}Consider the monotone environment. Given
any mechanism $M$, there exists an $X_{0}-$mechanism $M_{0}$ that
yields a better guarantee than $M$:
\[
\pi(M)\leq\pi(M_{0}).
\]
\end{prop}
The proof of proposition \ref{Proposition: U0 rich} is structured
as follows. First, we argue that the monotone environment is $X_{0}-$rich.
Given the permissive nature of the set $U_{0}$, this is straightforward.
Having established the appropriate form of richness, we apply theorem
\ref{Theorem 1: improvement} to obtain the result.

\subsection{\label{Subsection: incentive compatibility}Incentive compatibility}

In light of the lack of restrictions that the monotone environment
imposes on the agent's preferences, proposition \ref{Proposition: U0 rich}
should not be viewed as a theoretically surprising result. However,
the proposition is useful for obtaining stronger optimality results,
the development of which is the subject of the remainder of this section.
Proceeding, it is useful to first introduce some additional terminology:
\begin{defn*}
Given choice list $b\in\mathcal{B}$, if either $(x,p)$ dominates
$(y,q)$ or if there exists constant $\Delta$ and index $k$ such
that:
\begin{align*}
(x,p+\Delta) & =b_{k}\\
(y,q+\Delta) & \in\mathcal{B}_{k},
\end{align*}
then we say that $(x,p)$ is \emph{revealed directly preferred to
$(y,q)$ }for agent types in $U(b)$. 
\end{defn*}
The allocation $(x,p)$ is revealed directly preferred to $(y,q)$
if the choice data (or monotonicity of the agent's preferences) directly
implies that $(x,p)$ is preferred to $(y,q)$. Because the agent's
preferences are transitive, it is furthermore possible to string together
sequences of direct revealed preferences to make more subtle inferences:
\begin{defn*}
Given choice list $b\in\mathcal{B}$, if there exists a finite sequence
$(x_{1},p_{1}),...,(x_{J},p_{J})$ such that: 
\begin{enumerate}
\item $(x_{1},p_{1})=(x,p)$;
\item $(x_{J},p_{J})=(y,q)$;
\item $(x_{j},p_{j})$ is directly revealed preferred to $(x_{j+1},p_{j+1})$
for each $j<J$, 
\end{enumerate}
then we say that $(x,p)$ is \emph{revealed preferred} to $(y,q)$
for agent types in $U(b)$ and write $(x,p)\succeq_{b}(y,q)$.
\end{defn*}
We say that $(x,p)$ is revealed preferred to $(y,q)$ if it is possible
to construct a sequence of allocations directly revealed preferred
to one another that begins with $(x,p)$ and ends with $(y,q)$.

Given an $X_{0}-$mechanism $M$, what can we say about which allocations
included in $M$ are individually rational and incentive compatible
for particular types of agents? Define as follows:
\begin{align*}
C_{b}(M): & =\big\{(x,p)\in M\vert(y,q)\in M,(y,q)\succeq_{b}(x,p)\implies(y,q)=(x,p)\big\}.
\end{align*}
The set $C_{b}(M)$ is the set of allocations $(x,p)\in M$ with the
property that no distinct allocation $(y,q)\in M$ is revealed preferred
by the agent types in $U(b)$ to $(x,p)$. By construction, we have
the following: 
\begin{fact*}
Suppose that $M$ is an $X_{0}-$mechanism. If allocation $(x,p)\in C_{b}(M)$,
then there exists an agent type $u\in U(b)$ to whom the allocation
$(x,p)$ is assigned by mechanism $M$.
\end{fact*}
Thus, if the principal's choice data does not \emph{rule out} the
allocation of $(x,p)$ to some agent type in the group $U(b)$, then
the mechanism $M$ necessarily allocates $(x,p)$ to some type $u\in U(b)$.
Furthermore, notwithstanding a caveat pertaining to tie-breaking that
is presented in the technical appendix as part of our proof of lemma
\ref{Lemma 2: computing the guarantee}, the converse essentially
obtains: \emph{every }allocation that is assigned by mechanism $M$
to some agent type in $u\in U(b)$ belongs to the choice set set $C_{b}(M)$.
Define as follows:

\[
\Pi_{b}(M):=\underset{(x,p)\in C_{b}(M)}{\min}\pi(x,p).
\]
The quantity $\Pi_{b}(M)$ is the worst-case payoff for the principal
against the set $C_{b}(M)$. Thus, we obtain an expression of the
principal's payoff:
\begin{lem}
\label{Lemma 2: computing the guarantee}Consider the monotone environment,
and suppose that $X_{0}-$mechanism $M$ breaks ties in favor of the
principal. Then $M$ guarantees the principal the following payoff:
\begin{equation}
\Pi(M):=\int_{\mathcal{B}}\Pi_{b}(M)\D\mu_{0}(b).\label{Characterization: optimal mechanisms monotone environment}
\end{equation}
 
\end{lem}
Thus-far, we have shown both that $X_{0}-$mechanisms are optimal,
and also how to compute the payoff to a given $X_{0}-$mechanism.
The next step is to study optimal pricing. 

\subsection{\label{Subsection: prices}Prices}

Optimal mechanisms use prices that are tightly related to the bounds
on utility differences implied by the principal's data. It will be
useful to introduce a notation for these bounds. For each choice list
$b\in\mathcal{B}$ and reference characteristic $x\in X_{0}$, define
the set $\mathcal{P}_{b}(x)$ as follows:
\[
\mathcal{P}_{b}(x):=\{y\in X_{0}\vert\text{there exist prices \ensuremath{p,q} such that }(x,p)\succeq_{b}(y,q)\}.
\]
Given reference characteristic $x\in X_{0}$, the set $\mathcal{P}_{b}(x)$
is the set of reference characteristics $y$ such that $(x,p)$ is
certainly preferred to $(y,q)$ by agents in group $U(b)$, for appropriate
prices $p$ and $q$. Put differently, these are the characteristics
$y$ for which the following difference is bounded above:
\[
u(x)-u(y).
\]
It will be useful to introduce a notation for this upper bound. For
each $x\in X_{0}$ and $y\in\mathcal{P}_{b}(x)$, define $V_{b}(x,y)$
as follows:
\[
V_{b}(x,y):=\max\{p-q\vert(x,p)\succeq_{b}(y,q)\big\}.
\]
The significance of this quantity is as follows:
\[
(x,p)\succeq_{b}(y,q)\iff V_{b}(x,y)\geq p-q.
\]
Thus, if a mechanism $M$ includes both allocations and the principal
would like to allocate $(x,p)$ to agents who choose choice list $b\in\mathcal{B}$
in her data, it must be the case that prices $p,q$ satisfy the above
inequality. Moreover, as we demonstrate, optimal mechanisms use prices
for which this bound is tight.
\begin{defn}
Given an $X_{0}-$mechanism $M$, we call $M$ a \emph{reference mechanism
}if for each $(x,p)\in M$ there exists a sequence of allocations
$(x_{1},p_{1}),...,(x_{J},p_{J})\in M$ and a sequence of choice lists
$b_{1},...,b_{J}$ such that:
\begin{enumerate}
\item $(x_{1},p_{1})=(x,p);$
\item $(x_{J},p_{J})=(0,0);$
\item $(x_{1},p_{1})\succeq_{b_{1}}...\succeq_{b_{J}}(x_{J},p_{J});$
\item $p=\sum_{j=1}^{J-1}V_{b_{j}}(x_{j},x_{j+1}).$
\end{enumerate}
\end{defn}
Reference mechanisms use prices that are derived from ``summing up''
the inequalities implied by the principal's data.
\begin{lem}
\label{Lemma 3}Given any mechanism $M_{0}$, there exists a reference
mechanism $M$ that yields a better guarantee than $M_{0}$:
\[
\pi(M_{0})\leq\pi(M).
\]
\end{lem}

\subsection{\label{subsection: optimal mechanisms}Optimal mechanisms}

We offer two remarks. First, our proof of lemma \ref{Lemma 3}, which
is presented in the appendix, provides guidance on how to construct
optimal prices. Second, because there are only finitely many reference
mechanisms, and we have already shown how to compute the payoff to
a given reference mechanism, we have thus established both that there
exists a reference mechanism that is optimal for the monotone environment,
and provided a procedure for identifying it.
\begin{thm}
\label{Theorem 2:  optimal reference mechanisms}There exists a reference
mechanism that yields the highest-possible guarantee. Equivalently,
this mechanism is a maximizer for the function $\Pi$.
\end{thm}

\section{\label{SECTION: UPDATE MECHANISMS}Extrapolation}

This section studies the form of optimal mechanisms for environments
other than the monotone environment considered in section \ref{SECTION: THE MONOTONE ENVIRONMENT}.
In particular, we consider two cases: first, in which the principal
knows that utility is homogeneous degree $t$ for some range of values
$T$, and second in which the principal knows that utility exhibits
diminishing returns. These environments are unified by the feature
that the principal has some information about how the agent's preferences
scale across vertically differentiated allocations, but has no information
about how the agent values horizontally differentiated allocations.
Because we restrict attention to the case in which the set of characteristics
is a vector space \textemdash{} e.g., a characteristic $x$ is a vector
of quality or quantity attributes \textemdash{} we interpret this
exercise as one in separability-robust multidimensional screening.
It will be convenient to introduce the following notation:
\[
X^{*}:=\big\{ x\in X\vert x\text{ is vertically differentiated from some nonzero characteristic \ensuremath{\widehat{x}\in X_{0}}}\big\}.
\]
In words, $X^{*}$ is the set of characteristics that are unambiguously
better (or worse) than some reference characteristic $\widehat{x}$. 
\begin{defn*}
\label{Definition 1:  update mechanisms}Call mechanism $M=(y,q)$
an \emph{update mechanism }if $M$ is an $X^{*}-$mechanism. 
\end{defn*}
All of the optimal mechanisms of this section will be update mechanisms.

\subsection{\label{Subsection: the homogeneous environment}The homogeneous environment }

Thus-far, we have focused our attention on the case in which the set
of feasible types $U$ includes every increasing utility function.
As we have just seen, this informational environment naturally yields
optimal mechanisms that only allocate to the agent characteristics
in the principal's data set. However, this specification of the type
space might be viewed as an extreme case, and our model yields richer
results when the principal has more information. 

For a first example, consider the additional hypothesis that the agent's
utility is homogeneous.\footnote{Throughout this section, we assume that $X$ is a subset of an arbitrary
vector space $V$. We say that $u:X\to\mathbb{R}_{+}$ is \emph{homogeneous
degree $t$ }if $u$ is the restriction to $X$ of some function $v:V\to\mathbb{R}_{+}$
with the property that $v(\lambda x)=\lambda^{t}v(x)$ for each $x\in V$
and each $\lambda\geq0$. We use $t$ for degree rather than the typical
$k$ to avoid confusion with the index for our choice sets $\mathcal{B}_{k}$. } Given set $T\subset\mathbb{R}_{+}$, define as follows: 
\[
U^{\updownarrow}:=\big\{ u\in U_{0}\vert u\text{ is homogeneous degree \ensuremath{t} for some \ensuremath{t\in T}\ensuremath{\big\}}. }
\]
We refer to the situation in which the set of feasible types $U$
is equal to $U^{\updownarrow}$ as the \emph{homogeneous environment.} 

In the homogeneous environment, the principal's data is informative
about not only the agent's valuations for characteristics in $X_{0}$,
but also for many other characteristics. Consequently, in general
it is \emph{not} the case that optimal mechanisms only allocate to
the agent reference allocations. Define as follows:
\[
X^{\updownarrow}:=\big\{ x\in X\vert x=\lambda\widehat{x}\text{ for some reference allocation \ensuremath{\widehat{x}\in X_{0}} and some scalar \ensuremath{\lambda}\ensuremath{\big\}}}.
\]

\begin{prop}
\pretolerance=-1 \label{Proposition 2: U homogeneous rich}Suppose that the set of
characteristics $X$ is convex, and consider the homo\-geneous environment.
Given any mechanism $M$, there exists an $X^{\updownarrow}-$mechanism
$M_{\updownarrow}$ that yields a better guarantee:
\[
\pi(M)\leq\pi(M_{\updownarrow}).
\]
\end{prop}
In section \ref{Appendix: homogeneous} of the appendix, we use proposition
\ref{Proposition 2: U homogeneous rich} to explicitly solve a special
case of the homogeneous environment, with some additional restrictions
on the principal's data and her cost function $c$. More broadly,
the proposition shows that if the set of characteristics $X$ is convex
and the agent is known to have homogeneous utility of some degree
$t$, then there are optimal mechanisms that allocate to the agent
characteristics that are proportional to the reference allocations.
The interpretation of this result is straightforward: while homogeneity
provides the principal with information about how the agent's utility
might scale vertically, it says nothing about how the agent values
horizontally differentiated characteristics. Because monotonicity
also imposes no requirements on how the agent values horizontally
differentiated characteristics, the principal does best to avoid assigning
such allocations to the agent.

\subsection{\label{Subsection: the diminishing returns environment}The diminishing
returns environment}

One natural environment in which a particular class of update mechanisms
arise as optimal is when the agent's utility exhibits diminishing
returns.\footnote{Throughout this subsection of the paper, we again assume that $X$
is a subset of a vector space $V$. We say that $u$ exhibits \emph{diminishing
returns} if $u:X\to\mathbb{R}_{+}$ is the restriction to $X$ of
some function $v:V\to\mathbb{R}_{+}$ with the property that $\nicefrac{v(\lambda x)}{\lambda}$
is decreasing in $\lambda$ for each $x\in V$. } Given constant $u_{0}$, define the \emph{diminishing returns }environment
as follows:
\[
U^{\downarrow}:=\big\{ u\in U_{0}\vert u\text{ suffers diminishing returns}\big\}.
\]
Much of our discussion in this section mirrors our discussion of the
homogeneous environment. As before, knowledge that the agent is willing
to pay price $p$ for allocation $x$ contains non-trivial information
about the agent's willingness to pay for every allocation that is
smaller than $x$. Unlike in the homogeneous environment, however,
the principal's data is not informative about how the agent values
characteristics that are larger than the reference allocations. Define
as follows:
\[
X^{\downarrow}:=\big\{ x\in X\vert x=\lambda\widehat{x}\text{ for some reference allocation \ensuremath{\widehat{x}\in X_{0}\text{ and some scalar \ensuremath{\lambda\leq1}}\big\}}}.
\]

\begin{prop}
\pretolerance=-1 \label{Proposition 3:  U diminishing rich}Suppose that the set of
characteristics $X$ is convex, and consider the diminishing returns
environment. Given any mechanism $M$, there exists an $X^{\downarrow}-$mechanism
$M_{\downarrow}$ that yields a better guarantee:
\[
\pi(M)\leq\pi(M_{\downarrow}).
\]
\end{prop}

\section{\label{SECTION SIX:  DISCUSSION}Discussion}

Stepping back from the particulars of our model, what is the economic
content of our finding that update mechanisms are optimal? Simply
put, update mechanisms are optimal because they only assign allocations
to the agent that are unambiguously better or worse than the reference
allocations in the data set. Because the agent's preferences are monotone
\textemdash{} which corresponds to free disposal under quantity interpretations
\textemdash{} the principal has information about how the agent might
value two goods when the first is superior to the second in every
component. Consequently, there are circumstances in which it is payoff-improving
for her to offer allocations that differ from those in her data set,
as is generically the case when she uses an update mechanism. 

However, because the agent's utility in our model is not separable,
it is not possible for the principal to make useful extrapolations
about his willingness-to-pay for alternatives that are horizontally
differentiated from those in her data set, even when she observes
population-level choices from many data sets. Consequently, the principal
does not have any information about how the agent might value two
goods when the first is superior to the second in some components
but inferior in others, unless she directly observes the agent choose
between the two goods in her data set (or between some dominating
or dominated alternatives). This unpredictably in the agent's preferences
can lead to both failures of individual rationality and also unpredictable
substitution patterns. 

How should our results be interpreted? One way to evaluate our contribution
from a normative perspective is to consider the complexity of our
optimal mechanisms. Arguably, update mechanisms are simple for two
reasons. First, update mechanisms assign the same allocation to every
agent type $u$ with a common dual type $u^{*}$. Interpreting the
mechanism design exercise as one in which the agent literally announces
his type to the principal, update mechanisms thus use a (potentially
much) smaller message space than some other types of mechanisms. 

A second way in which our optimal update mechanisms might be viewed
as simple is at the level of the individual allocation. Our result
that update mechanisms are optimal becomes increasingly sharper as
the complexity of the set of characteristics $X$ increases. For example,
if $X$ is the Cartesian product of $N$ totally ordered sets $(X_{n},\leq_{n})$,
then the ratio of the size of the set of vertically differentiated
characteristics $X^{*}$ to the size of entire design space $X$ declines
exponentially as the number of reference allocations $\vert X_{0}\vert$
and $N$ increase proportionally. Of course, this observation is more
meaningful for some applications \textemdash{} e.g., for a monopolist
who sells complex multi-attribute products \textemdash{} than for
others. 

As a positive description of behavior, the predictions of our model
seems to be at least anecdotally consistent with observation. For
example, automobile manufacturers seem to in many (but not all) years
offer updated model-year versions of their products that more closely
resemble an improved version of last year's model than an entirely
new vehicle. Similarly, technology companies that sell a variety of
e.g. computers or cell phones might regularly offer improved versions
of existing products, and less frequently drop existing products or
introduce inexpensively-priced products that are horizontally differentiated
from flagship offerings. At the very least, our results highlight
virtues of these strategies. 

Finally, this paper hopes to be useful by providing an example of
how the tools of robust mechanism design can be integrated with choice
data to provide solutions to economic design problems. In particular,
this approach seems to be promising for problems in which data contains
useful but somehow limited information about preferences or other
features of the environment.

\appendix

\section{Omitted technical material, section \ref{SECTION FOUR:  ANALYSIS}}

The following technical lemma supports our proof of theorem \ref{Theorem 1: improvement}:
\begin{lem}
\label{Lemma: discrete type distributions}Given any mechanism $M$
and type distribution $\mu\in\Delta_{0}$, there exists discrete type
distribution $\mu^{D}\in\Delta_{0}$ such that: 
\[
\pi(M\vert\mu^{D})\leq\pi(M\vert\mu).
\]
\end{lem}
\begin{proof}
Let $M$ and $\mu$ be as described. For each $b\in\mathcal{B}$,
there exists $u_{b}\in U(b)$ such that:
\[
\pi\big(y(u_{b}),q(u_{b})\big)\mu\big(U(b)\big)\leq\int_{U(b)}\pi\big(y(u),q(u)\big)\D\mu.
\]
Define $\mu^{D}$ as follows:
\[
\mu^{D}(u)=\begin{cases}
\mu\big(U(b)\big) & u=u_{b}\\
0 & else.
\end{cases}
\]
We have $\pi(M\vert\mu^{D})\leq\pi(M\vert\mu)$, as desired.
\end{proof}
Next, we provide a proof of the existence of an optimal mechanism,
under some technical hypotheses not imposed in the body of the paper:
\begin{lem}
\label{Lemma: existence}Suppose that the set of characteristics $X$
is finite and the set of feasible types $U$ is compact. If the set
of feasible types is $C-$rich, then there exists an optimal $C-$mechanism.
\end{lem}
\begin{proof}[Proof of lemma \ref{Lemma: existence}]
First, we show that the principal's payoff $\pi(M)$ has a finite
supremum. Because the set of feasible types $U$ is uniformly bounded,
there exists a finite price $P$ such that all individually rational
mechanisms include only allocations $(x,p)$ with $p<P$. Accordingly,
$\sup\pi(M)<\infty$. 

Second, let $M_{n}$ be a sequence of mechanisms with guarantees that
approach this supremum. Without loss of generality, suppose that each
$M_{n}$ breaks ties in favor of the principal, for every type of
agent. Note that this is a well-defined criterion, because each $M_{n}$
includes only finitely many distinct allocations. It will be convenient
to interpret mechanisms as sets of allocations rather than as direct
mechanisms. 

Proceeding, because $X$ is finite, there are only finitely many subsets
of $X$. Consequently, there exists a fixed set $A\subset X$ and
subsequence $n_{k}$ of $n$ such that the set of distinct characteristic
vectors allocated to some type of agent is exactly $A$ for each $M_{n_{k}}$.
Thus, each $M_{n_{k}}$ can be expressed as follows:
\[
M_{n_{k}}=\Big\{\big(x,p_{n_{k}}(x)\big)\vert x\in A\Big\},
\]
where $p_{n_{k}}:A\to\mathbb{R}_{+}$ gives the price assigned to
characteristic $x\in A$ by mechanism $M_{n_{k}}$. Furthermore, because
the sequence $p_{n_{k}}$ is uniformly bounded and has a finite domain,
$p_{n_{k}}$ converges uniformly to some $p^{\infty}:A\to\mathbb{R}_{+}$.
Define the mechanism $M^{\infty}$ as follows, with ties again broken
in favor of the principal:
\[
M^{\infty}=\Big\{\big(x,p^{\infty}(x)\big)\vert x\in A\Big\}.
\]
We claim that $\pi(M^{\infty})\geq\lim\,\pi(M_{n_{k}})$. To see why,
let $b\in\mathcal{B}$, and consider the cell of agent types $U(b)$.
Because $M^{\infty}$ includes only finitely many distinct allocations,
there are consequently only finitely many allocations assigned by
$M^{\infty}$ to types in $U(b)$. Let $u\in U(b)$. Denote by $\big(x,p^{\infty}(x)\big)$
his allocation under $M^{\infty}$, and similarly $\big(x_{n_{k}},p_{n_{k}}(x_{n_{k}})\big)$
his allocation under $M_{n_{k}}$. We claim the following:
\begin{equation}
\underset{k}{\liminf}\,\pi\big(x_{n_{k}},p_{n_{k}}(x_{n_{k}})\big)\leq\pi\big(x,p^{\infty}(x)\big).\label{Existence inequality}
\end{equation}
To see why, note that because $A$ is finite, there exists subsequence
$n_{k_{j}}$ of $n_{k}$ such that $x_{n_{k_{j}}}=x'$ for some $x'\in A$
for all $j$. Moreover, we have the following:
\[
u(x')-p_{n_{k_{j}}}(x')\geq u(x)-p_{n_{k_{j}}}(x)\,\forall k\implies u(x')-p^{\infty}(x')\geq u(x)-p^{\infty}(x).
\]
Consequently, $\big(x',p^{\infty}(x')\big)$ is individually rational
and incentive compatible for $u$, under mechanism $M^{\infty}$.
Finally, we have the following limit:
\[
\pi\big(x',p_{n_{k_{j}}}(x')\big)\to\pi\big(x',p^{\infty}(x')\big).
\]
Thus, because $M^{\infty}$ breaks ties in favor of the principal,
inequality \ref{Existence inequality} obtains. Assembling the pieces,
we have established that for any allocation assigned to some type
$u\in U(b)$ by $M^{\infty}$, we can find a sequence of allocations
assigned to $u$ by $M_{n_{k_{j}}}$ that do no better (in the limit)
for the principal than the $M^{\infty}$ allocation. Because there
are only finitely many distinct allocations assigned to each cell
of agents, and only finitely many cells of agents, this is sufficient
to establish that $\pi(M^{\infty})\geq\lim\,\pi(M_{n_{k}})=\sup\pi(M)$.
Having established the existence of an optimal mechanism, the existence
of an optimal update mechanism follows directly from theorem \ref{Theorem 1: improvement}.
\end{proof}

\section{Omitted technical material, section \ref{SECTION: THE MONOTONE ENVIRONMENT}}

\subsection{Subsection \ref{Subsection: characteristics}}
\begin{proof}[Proof of proposition \ref{Proposition: U0 rich}]

In light of theorem \ref{Theorem 1: improvement}, it is sufficient
to show that $U_{0}$ is $X_{0}-$rich. Proceeding, let $u\in U_{0}$:
i.e., suppose that $u(0)=0$, that $u$ is upper semicontinuous, and
that $u$ is increasing. Let $u_{X_{0}}$ be the corresponding dual
type with respect to the set of reference allocations $X_{0}$. We
claim that $u_{X_{0}}\in U_{0}$.

First, because $0$ is the minimal element of $X$, we have that $u_{X_{0}}(0)=0$,
as required.\linebreak
Second, we claim that $u_{X_{0}}$ is increasing. Suppose
that $x\geq y$, and let $z\in X_{0}$. If $z\leq y$, then the transitivity
of $\geq$ implies directly that $z\leq x$. Thus, by definition,
$u_{X_{0}}$ is increasing. Finally, we claim that $u_{X_{0}}$ is
upper semicontinuous. This follows from the upper semicontinuity of
$u$ and that $X_{0}$ is closed. Accordingly, $u_{X_{0}}\in U_{0}$.
Thus, $U_{0}$ is $X_{0}-$rich.
\end{proof}

\subsection{Subsection \ref{Subsection: prices}}

It will be useful to first make an intermediate refinement to the
set of potentially optimal mechanisms for the monotone environment.
Accordingly, define as follows:
\begin{defn}
\label{Definition: empirical prices}Given $X_{0}-$mechanism $M$,
we say that $M$ has \emph{empirical prices }if for each $(x,p)\in M$
there exists a sequence of allocations $(x_{1},p_{1}),...,(x_{J},p_{J})\in M$
and a sequence of choice lists $b_{1},...,b_{J}$ such that:
\begin{enumerate}
\item $(x_{1},p_{1})=(x,p)$;
\item $(x_{J},p_{J})=(0,0)$;
\item $(x_{1},p_{1})\succeq_{b_{1}}...\succeq_{b_{J}}(x_{J},p_{J})$.
\end{enumerate}
\end{defn}
We say that a mechanism $M$ uses empirical prices if each allocation
is priced in order to be consistent with the inferences that the principal
is able to make from her choice data. There is no loss of optimality
to restrict attention to mechanisms that use empirical prices:
\begin{lem}
\label{Lemma 6}Suppose that $M$ is an $X_{0}-$mechanism that assigns
only positive-payoff allocations to the agent. Then there exists an
$X_{0}-$mechanism $M'$ with empirical prices that guarantees the
principal a payoff that is at least as large as $M$:
\[
\pi(M)\leq\pi(M').
\]
\end{lem}
\begin{proof}[Proof of lemma \ref{Lemma 6}]
Let $M$ be as described, and fix choice list $b\in\mathcal{B}$.
Define $M^{+}$ as the set of allocations $(x,p)\in M$ that satisfy
the criteria of definition \ref{Definition: empirical prices}, and
as $M^{-}$ the set of allocations in $M$ which do not. How does
excluding the allocations in $M^{-}$ from $M$ change the choice
set $C_{b}(M)$? We claim that one of the two following conditions
must hold:
\begin{enumerate}
\item $C_{b}(M^{+})\subset C_{b}(M)$;
\item $(0,0)\in C_{b}(M)$. 
\end{enumerate}
To see why, suppose that the choice set $C_{b}(M^{+})$ contains some
allocation $(x,p)$ that is not contained in $C_{b}(M)$. By definition
of $M^{+}$, there exists a sequence $(x,p)_{j}$ in $M$ satisfying
the criteria of definition \ref{Definition: empirical prices}, with
$(x,p)_{1}=(x,p)$. Furthermore, if $(x,p)\notin C_{b}(M)$, then
there exists $(y,q)\in M^{-}$ such that:
\[
(y,q)\succeq_{b}(x,p).
\]
Combining these two facts yields the existence of a sequence of allocations
$(y,q)_{j}$ in $M$ satisfying the criteria of definition \ref{Definition: empirical prices},
with $(y,q)_{1}=(y,q)$. This is contrary to our hypothesis that $(y,q)\in M^{-}$.
Thus, we conclude that one of the two conditions above holds. Given
our hypothesis that $M$ assigns only profitable allocations, this
is sufficient to establish our claim.
\end{proof}
It is possible to refine lemma \ref{Lemma 6} considerably. To see
why, note that while mechanisms that use empirical prices use prices
that lie within some constraints that are implied by the data, this
criterion says nothing about whether or not these constraints are
tight. This is the content of lemma \ref{Lemma 3}, which we state
in the body of the paper.
\begin{proof}[Proof of lemma \ref{Lemma 3}]
In light of proposition \ref{Proposition: U0 rich} and lemma \ref{Lemma 6},
we restrict attention to the case in which $M_{0}$ is an $X_{0}$
mechanism with empirical prices. Our approach will be to consider
a constrained maximization problem that is related to the problem
of maximizing the principal's guarantee, and show that the solution
to this maximization problem is a reference mechanism $M$. We then
verify that this mechanism $M$ indeed guarantees the principal a
larger payoff than the original mechanism $M$. Define as follows:
\[
X^{M_{0}}:=\big\{ x\vert(x,p_{0})\in M_{0}\text{ for some \ensuremath{p_{0}\big\}.}}
\]
The set $X^{M_{0}}\subset X_{0}$ is the set of characteristics that
appear in the mechanism $M_{0}$. For the entirety of the proof, we
restrict attention to mechanisms $M$ with the property that $(x,p)\in M$
for some price $p$ if and only if $x\in X^{M_{0}}$. Thus, we restrict
attention to mechanisms $M$ that allocate exactly the same characteristics
to the agent as does the mechanism $M_{0}$, but at potentially different
prices than the latter.

It will be convenient in places to interpret mechanisms as a price
lists $p:X^{M_{0}}\to\mathbb{R}_{+}$, rather than as sets of allocations
$M\subset X^{M_{0}}\times\mathbb{R}_{+}$.We reserve the notation
$p_{0}$ for the price vector that corresponds to mechanism $M_{0}$,
so that $\big(x,p_{0}(x)\big)\in M_{0}$ for each $x\in X^{M_{0}}$.

Proceeding, for each pair of characteristics $x,y\in X^{M_{0}}$ and
each price list $p:X^{M_{0}}\to\mathbb{R}_{+}$, there are potentially
between $0$ and $\vert\mathcal{B}\vert$ choice lists $b\in\mathcal{B}$
for which the following binary relation is satisfied:
\begin{equation}
\big(x,p(x)\big)\succeq_{b}\big(y,p(y)\big).\label{Constraint 1}
\end{equation}
Equivalently, $p(x)$ and $p(y)$ satisfy the following inequality:
\begin{equation}
V_{b}(x,y)\geq p(x)-p(y).\label{Constraint 2}
\end{equation}
Given a pair of allocations $x,y\in X^{M_{0}}$ and a choice list
$b\in\mathcal{B}$, we label inequality \ref{Constraint 2} as $[x\to y\vert b]$.
Finally, we label the set of all such inequalities that are satisfied
by the given price list $p_{0}$ as $\mathcal{C}$. We interpret these
inequalities as constraints, and study the set $\mathcal{P}$ of price
lists $p$ that satisfy each constraint in $\mathcal{C}$. In particular,
we claim that $\mathcal{P}$ has a maximum element in the product
order: 
\[
\exists p^{*}\in\mathcal{P}:p^{*}(x)\geq p(x)\,\forall x\in X^{M_{0}}\,\forall p\in\mathcal{P}.
\]
Establishing the existence of this maximum price list is straightforward.
First, note that while increasing the price $p(x)$ assigned to characteristic
$x$ tightens each constraint $[z\to y\vert b]\in\mathcal{C}$ with
$z=x$, it either relaxes or does not affect every constraint $[z\to y\vert b]\in\mathcal{C}$
with $z\neq x$. Consequently, if price lists $p,p'$ belong to the
set $\mathcal{P}$, then so does their pointwise-maximum. Second,
by construction the set $\mathcal{P}$ is compact. These two facts
establish the existence of a maximal element $p^{*}$, as desired.

There are two remaining details to our argument. First, we need to
establish that the mechanism $M^{*}$ that corresponds to the price
list $p^{*}$ provides a larger guarantee than $M$, as promised.
To see why this is true, note that by construction $M^{*}$ satisfies
every constraint in $\mathcal{C}$. This is sufficient to establish
the following:
\[
C_{b}(M^{*})\subset C_{b}(M_{0})\,\forall b\in\mathcal{B}.
\]
 Because $p^{*}(x)\geq p_{0}(x)$, this in turn establishes the following:
\[
\Pi_{b}(M^{*})\geq\Pi_{b}(M_{0})\forall b\in\mathcal{B}.
\]
This establishes that $M^{*}$ provides a larger guarantee than $M_{0}$,
as desired. Finally, we are left to show that $M^{*}$ is indeed a
reference mechanism. To see why this holds, note that because $p^{*}$
is the maximum of $\mathcal{P}$, for every characteristic $x\in X^{M_{0}}$
there exists a characteristic $y\in X^{M_{0}}$ and a choice list
$b\in\mathcal{B}$ such that the constraint $[x\to y\vert b]$ both
belongs to $\mathcal{C}$ and is binding. This is sufficient to establish
that $M^{*}$ is a reference mechanism.
\end{proof}

\subsection{Subsection \ref{Theorem 2:  optimal reference mechanisms}}
\begin{proof}[Proof of theorem \ref{Theorem 2:  optimal reference mechanisms}]
Suppose that $M$ is an $X_{0}-$mechanism, and let $M$ break ties
in favor of the principal. The substance of the proof lies in establishing
that the map $\Pi$ indeed gives the correct payoff for an $X_{0}-$mechanism
$M$. That is, we first demonstrate that the following equality holds
for $M$:
\[
\pi(M)=\Pi(M).
\]
Fix choice list $b\in\mathcal{B}$. Because $U=U_{0}$ includes \emph{every
}utility function $u:X\to\mathbb{R}_{+}$ that is consistent with
monotonicity, there exists a type $u\in U(b)$ that corresponds to
any choice pattern that is consistent with both the choice list $b$
and the monotonicity requirement.\footnote{Because we work with $X_{0}-$mechanisms \textemdash{} i.e., mechanisms
with only finitely many distinct allocations \textemdash{} our requirement
that $u$ be upper semicontinuous does not complicate our argument.} Because the set $C_{b}(M)$ excludes exactly the allocations that
are inconsistent with the data and monotonicity, every allocation
$(x,p)\in C_{b}(M)$ is assigned by $M$ to some type of agent $u\in U(b)$. 

As a final detail, there are knife-edge circumstances in which it
might be incentive compatible to assign allocations $(y,q)\notin C_{b}(M)$
to agent types $u\in C_{b}(M)$, in cases of indifference. Our hypothesis
that $M$ breaks ties in favor of the principal ensures that the principal's
payoff is unaffected by this complication. To see why, note that if
$\pi(y,q)\geq\Pi_{b}(M)$, then doing so does not affect the principal's
\emph{worst-case }payoff. If alternatively it is true that $\pi(y,q)<\Pi_{b}(M)$,
then $M$ breaks ties against the allocation $(y,q)$. Thus, $\pi(M)=\Pi(M)$,
as desired.

Finally, lemma \ref{Lemma 3} justifies restricting our search for
an optimal mechanism to reference mechanisms. Because there are only
finitely many reference mechanisms, the existence of a reference mechanism
that maximizes the principal's payoff is immediate. This completes
the proof.
\end{proof}

\section{Omitted technical material, section \ref{SECTION: UPDATE MECHANISMS}}
\begin{proof}[Proof of proposition \ref{Proposition 2: U homogeneous rich}]
In light of theorem \ref{Theorem 1: improvement}, it is sufficient
to show that $U^{\updownarrow}$ is $X^{\updownarrow}-$rich. Proceeding,
let $u\in U^{\updownarrow}$: i.e., suppose that $u(0)=0$, that $u$
is increasing, that $u$ is homogeneous degree $t$ for some $t\in T$,
and that $u$ is upper semicontinuous. We write $u_{\updownarrow}$
as shorthand for the dual type $u_{X^{\updownarrow}}$ with respect
to the set of allocations $X^{\updownarrow}$. We claim that $u_{\updownarrow}$
belongs to $U^{\updownarrow}$.

First, we claim that $u_{\updownarrow}\in U_{0}$. That $u(0)=0$
and that $u_{\updownarrow}$ is increasing is inherited directly from
$u$; see the proof of proposition \ref{Proposition: U0 rich} for
details. Furthermore, because $u$ is upper semicontinuous and $X^{\updownarrow}$
is closed, $u_{\updownarrow}$ is upper semicontinuous. Thus, $u_{\updownarrow}\in U_{0}$.

Second, we claim that $u_{\updownarrow}$ is homogeneous of the same
degree $t$ as the parent type $u$. Thus, we show that for each $x\in X$
and each $\lambda\geq0$ with $\lambda x\in X$, we have the following:
\begin{equation}
u_{\updownarrow}(\lambda x)=\lambda^{t}u_{\updownarrow}(x).\label{Prop 1 inequality 1}
\end{equation}
Proceeding, choose $x\in X$ and $\lambda\geq0$ with $\lambda x\in X$.
There are two cases to consider. Suppose first that $x\in X^{\updownarrow}$.
By construction, $\lambda x\in X^{\updownarrow}$. Because $u=u_{\updownarrow}$
on $X^{\updownarrow}$, equality \ref{Prop 1 inequality 1} follows
immediately. Suppose alternatively that $x\notin X^{\updownarrow}$.
The following equality obtains straightforwardly from e.g. argument
by contradiction:
\[
\phi_{X^{\updownarrow}}^{u}(\lambda x)=\lambda\phi_{X^{\updownarrow}}^{u}(x).
\]
This is sufficient to establish that equality \ref{Prop 1 inequality 1}
again holds, as desired. Accordingly, $u_{\updownarrow}$ is homogeneous
degree $t$. Because we have already argued that $u_{\updownarrow}\in U_{0}$,
this is sufficient to establish that $u_{\updownarrow}\in U^{\updownarrow}$.
Thus, $U^{\updownarrow}$ is $X^{\updownarrow}-$rich.
\end{proof}
\begin{proof}[Proof of proposition \ref{Proposition 3:  U diminishing rich}]
In light of theorem \ref{Theorem 1: improvement}, it is sufficient
to show that $U^{\downarrow}$ is $X^{\downarrow}-$rich. Proceeding,
let $u\in U^{\downarrow}$: i.e., suppose that $u\in U_{0}$ and that
$u$ exhibits diminishing returns, . We write $u_{\downarrow}$ as
shorthand for the dual type $u_{X^{\downarrow}}$ with respect to
the set of allocations $X^{\downarrow}$.

We claim that $u_{\downarrow}$ belongs to $U^{\downarrow}$. As in
the proof of proposition \ref{Proposition 2: U homogeneous rich},
it is straightforward to establish that $u_{\downarrow}\in U_{0}$.
More substantively, we claim that $u^{\downarrow}$ suffers diminishing
returns. Let $x\in X$ and let $\lambda>1$ with $\lambda x\in X$.
We claim the following:
\[
u_{\downarrow}(\lambda x)\leq\lambda u_{\downarrow}(x).
\]
To see why, note that by definition of $X^{\downarrow}$, there exist
characteristic $x_{0}\in X_{0}$ and scalar $\lambda_{0}\leq1$ such
that: 
\begin{align*}
u_{\downarrow}(\lambda x) & =u(\lambda_{0}x_{0}).
\end{align*}
Moreover, $\nicefrac{\lambda_{0}}{\lambda}x_{0}\in X^{\downarrow}$.
Consequently, by definition we have the following:
\begin{align*}
u_{\downarrow}(x) & \geq u_{\downarrow}\Big(\frac{\lambda_{0}}{\lambda}x_{0}\Big)\\
 & =u\Big(\frac{\lambda_{0}}{\lambda}x_{0}\Big).
\end{align*}
Because $\lambda\geq1$ and $u$ exhibits diminishing returns, this
is sufficient to establish that $u_{\downarrow}(\lambda x)\leq\lambda u^{\downarrow}(x)$.
Thus, $u_{\downarrow}$ exhibits diminishing returns. Accordingly,
$u_{\downarrow}\in U^{\downarrow}.$ We conclude that $U^{\downarrow}$
is $X^{\downarrow}-$rich, as desired.
\end{proof}

\section{\label{Appendix: homogeneous}Explicit solution for special case
of the homogeneous environment}

Suppose that the principal is a monopolist who sells complex products
to a consumer with unit demand. Each product has $N$ quality dimensions,
for $N$ finite, and the set of products $X=\mathbb{R}_{+}^{N}$.
The monopolist's marginal costs for each quality dimension are constant,
and the agent's utility is homogeneous degree $t$ for $t<1$ known
to the monopolist:
\[
U=\big\{ u:X\to\mathbb{R}_{+}\vert u\text{ is increasing,}u(0)=0,\text{ and \ensuremath{u\text{ is homogeneous degree \ensuremath{t}\ensuremath{\big\}}.}}}
\]
The monopolist observes choices from only one set of products. Moreover,
these products are strongly horizontally differentiated, prices are
strictly positive, and more expensive products have a larger markup
than their cheaper counterparts.\footnote{By strongly horizontally differentiated, we mean that for each allocation
$(x,p),(x',p')\in\mathcal{B}$, there exist quality dimensions $i,i'$
such that $x(i),x'(i')>0$ and $x(i'),x'(i)=0$, where we write $x(i)$
for the $i^{th}$ quality dimension of $x$. By markup, we mean the
quantity $\nicefrac{p}{c(x)}.$} 
\begin{prop}
There exists an optimal mechanism with only as many distinct allocations
as~there are contained in the data set $\mathcal{B}$. These allocations
are as follows, for each $(x,p)\in\mathcal{B}:$
\begin{align*}
\lambda & =\bigg(\frac{p}{tc(x)}\bigg)^{\frac{1}{1-t}}\\
(y,q) & =\big(\lambda x,\lambda^{t}p\big).
\end{align*}
\end{prop}
\begin{proof}
Proposition \ref{Proposition 2: U homogeneous rich} justifies restricting
our search for an optimal mechanism to a search for a mechanism that
proportionally scales each quality component. We proceed by first
maximizing the principal's worst-case payoff in a relaxed program
without incentive compatibility constraints. Second, we show that
the resulting mechanism yields the same payoff in the full program
as it does in the relaxed program. In doing so, we establish that
this mechanism is optimal for the principal. \\
\\
Consider the following maximization problem:
\begin{equation}
\underset{y,q}{\max}\big\{\pi(y,q)\vert(y,q)\text{ is individually rational for each }u\in U(b)\big\}.\label{Example 4: 1}
\end{equation}
For each $b=(x,p)\in\mathcal{B}$, define as follows:
\[
u_{b}(z):=\underset{}{\big(\max\{r\vert z\geq rx\}\big)^{t}}p.
\]
Because $x,\widehat{x}$ are strongly horizontally differentiated
for each pair $x,\widehat{x}$, type $u_{x}$ satisfies the following
equality for each $z\in X_{0}$:
\[
u_{b}(z)=\begin{cases}
p & z=x\\
0 & z\neq x.
\end{cases}
\]
Consequently, $u_{b}\in U(b).$ Moreover, individual rationality demands
that $u(x)\geq u_{b}(x)$ for each $u\in U(b)$. Thus, individual
rationality of $(y,q)$ for $u_{b}$ is necessary and sufficient for
individual rationality for \emph{all }$u\in U(b)$. Accordingly, the
problem presented in \ref{Example 4: 1} is equivalent to the following
relaxed problem:
\[
\underset{y,q}{\max}\big\{\pi(y,q)\vert(y,q)\text{ is individually rational for }u_{b}\big\}.
\]
This problem is equivalent to the following:
\[
\underset{\underset{}{\{\lambda\vert\lambda x\in X\}}}{\max}\lambda^{t}p-\lambda c(x)
\]
Necessary and sufficient conditions for a solution $\lambda$ are
as follows:
\begin{align*}
\lambda=\lambda_{b} & :=\bigg(\frac{p}{tc(x)}\bigg)^{\frac{1}{1-t}}.
\end{align*}
The corresponding allocation $(y,q)$:
\begin{align*}
y=y_{b} & :=\lambda_{b}x\\
q=q_{b} & :=\lambda_{b}^{t}p.
\end{align*}
By hypothesis, $\lambda_{b}$ is strictly increasing in $p$. A direct
verification reveals that for $u\in U(b)$ and $b'=(x',p')\in\mathcal{B}$
with $p>p'$, we have:
\begin{equation}
u(y_{b})-q_{b}\geq u(y_{b'})-q_{b'}.\label{Example 5 inequality 1}
\end{equation}
Moreover, if $p>p'$, a direct calculation reveals that:
\begin{equation}
\pi(y_{b},q_{b})>\pi(y_{b'},q_{b'}).\label{Example 5 inequality 2}
\end{equation}
Assembling the pieces, let $M$ be the mechanism that assigns allocations
$(x_{b},q_{b})$ to each $u\in U(b)$, where it is incentive compatible
to do so. Inequalities \ref{Example 5 inequality 1} and \ref{Example 5 inequality 2}
jointly imply that if $(y_{\widehat{b}},q_{\widehat{b}})$ is incentive
compatible for $u\in U(b)$, then the following inequality must hold:
\[
\pi(y_{\widehat{b}},q_{\widehat{b}})\geq\pi(y_{b},q_{b}).
\]
Thus, the mechanism that we have just constructed has the same payoff
in the relaxed problem without incentive compatibility constraints
as it does in the full problem. Because this mechanism is optimal
for the relaxed problem, it is thus optimal for the full problem. 
\end{proof}
We emphasize two features of this solution. First, our assumption
about markups has the implication that more profitable allocations
$(x,p)\in\mathcal{B}$ receive larger scaling factors $\lambda$.
Consequently, if the allocation intended for type $u\in U(b)$ is
incentive compatible for type $u'\in U(b')$, then it must be the
case that the allocation intended for those in $U(b)$ yields a strictly
higher payoff for the principal than the allocation intended for those
in $U(b')$. Accordingly, any failures of incentive compatibility
are profit improving for the principal, and this feature drives why
it is optimal to include only one allocation intended for each cell
of agents. 

Second \textemdash{} and more importantly \textemdash{} we have deliberately
chosen our hypotheses to deliver a closed-form solution to the principal's
optimization problem. Inspection of the expression for $\lambda$
above reveals that it is generically optimal to choose $\lambda$
so that $\lambda y\neq x$ for any $x\in X_{0}$. Accordingly, this
example again provides a demonstration that it is not optimal in general
for the principal in our model to use a mechanism $M$ that corresponds
exactly to one of the observed choice sets $\mathcal{B}_{k}$.


\begin{thebibliography}{}

\bibitem[\protect\citeauthoryear{Amstrong}{Amstrong}{1996}]{Amstrong1996}
Amstrong, M. (1996).
\newblock {Multiproduct nonlinear pricing}.
\newblock {\em Econometrica\/}.

\bibitem[\protect\citeauthoryear{Antic}{Antic}{2014}]{Antic2014}
Antic, N. (2014).
\newblock {Contracting with Unknown Technologies}.
\newblock Unpublished working paper.

\bibitem[\protect\citeauthoryear{Auster}{Auster}{2018}]{Auster2018}
Auster, S. (2018).
\newblock {Robust contracting under common value uncertainty}.
\newblock {\em Theoretical Economics\/}~{\em 13\/}(1), 175--204.

\bibitem[\protect\citeauthoryear{Bergemann, Brooks, and Morris}{Bergemann
  et~al.}{2017}]{Brooks2017}
Bergemann, D., B.~Brooks, and S.~Morris (2017).
\newblock {Informationally Robust Optimal Auction Design}.
\newblock Unpublished working paper.

\bibitem[\protect\citeauthoryear{Bergemann and Schlag}{Bergemann and
  Schlag}{2011}]{Bergemann2011}
Bergemann, D. and K.~Schlag (2011).
\newblock {Robust monopoly pricing}.
\newblock {\em Journal of Economic Theory\/}.

\bibitem[\protect\citeauthoryear{Bergemann and Schlag}{Bergemann and
  Schlag}{2008}]{Bergemann2008}
Bergemann, D. and K.~H. Schlag (2008).
\newblock {Pricing without priors}.
\newblock {\em Journal of the European Economic Association\/}.

\bibitem[\protect\citeauthoryear{Braverman and Chassang}{Braverman and
  Chassang}{2015}]{Braverman2015}
Braverman, M. and S.~Chassang (2015).
\newblock {Data-Driven Incentive Alignment in Capitation Schemes}.
\newblock Unpublished working paper.

\bibitem[\protect\citeauthoryear{Brooks}{Brooks}{2013}]{Brooks2013}
Brooks, B. (2013).
\newblock {Surveying and selling: Belief and surplus extraction in auctions}.
\newblock Unpublished working paper.

\bibitem[\protect\citeauthoryear{Caillaud and Robert}{Caillaud and
  Robert}{2005}]{Caillaud2005}
Caillaud, B. and J.~Robert (2005).
\newblock {Implementation of the revenue-maximizing auction by an ignorant
  seller}.
\newblock {\em Review of Economic Design\/}.

\bibitem[\protect\citeauthoryear{Carroll}{Carroll}{2015}]{Carroll2015}
Carroll, G. (2015).
\newblock {Robustness and linear contracts}.
\newblock {\em American Economic Review\/}~{\em 105\/}(2), 536--563.

\bibitem[\protect\citeauthoryear{Carroll}{Carroll}{2017}]{Carroll2017}
Carroll, G. (2017).
\newblock {Robustness and Separation in Multidimensional Screening}.
\newblock {\em Econometrica\/}~{\em 85\/}(2), 453--488.

\bibitem[\protect\citeauthoryear{Chassang}{Chassang}{2013}]{Chassang2013}
Chassang, S. (2013).
\newblock {Calibrated Incentive Contracts}.
\newblock {\em Econometrica\/}~{\em 81\/}(5), 1935--1971.

\bibitem[\protect\citeauthoryear{Chawla, Hartline, and Nekipelov}{Chawla
  et~al.}{2017}]{Chawla2017}
Chawla, S., J.~Hartline, and D.~Nekipelov (2017).
\newblock {Mechanism Redesign}.

\bibitem[\protect\citeauthoryear{Chung and Ely}{Chung and
  Ely}{2007}]{Chung2007}
Chung, K.~S. and J.~C. Ely (2007).
\newblock {Foundations of dominant-strategy mechanisms}.
\newblock {\em Review of Economic Studies\/}~{\em 74\/}(2), 447--476.

\bibitem[\protect\citeauthoryear{Cole and Roughgarden}{Cole and
  Roughgarden}{2014}]{Cole2014}
Cole, R. and T.~Roughgarden (2014).
\newblock {The Sample Complexity of Revenue Maximization}.
\newblock In {\em Proceedings of the forty-sixth annual ACM symposium on Theory
  of computing}, New York, pp.\  243--252. ACM.

\bibitem[\protect\citeauthoryear{Dai and Toikka}{Dai and
  Toikka}{2017}]{Toikka2017}
Dai, T. and J.~Toikka (2017).
\newblock {Robust Incentives for Teams}.
\newblock Unpublished working paper.

\bibitem[\protect\citeauthoryear{Frankel}{Frankel}{2014}]{Frankel2014}
Frankel, A. (2014).
\newblock {Aligned delegation}.
\newblock {\em American Economic Review\/}~{\em 104\/}(1), 66--83.

\bibitem[\protect\citeauthoryear{Garrett}{Garrett}{2014}]{Garrett2014}
Garrett, D.~F. (2014).
\newblock {Robustness of simple menus of contracts in cost-based procurement}.
\newblock {\em Games and Economic Behavior\/}~{\em 87}, 631--641.

\bibitem[\protect\citeauthoryear{Gentzkow}{Gentzkow}{2007}]{Gentzkow2007}
Gentzkow, M. (2007).
\newblock {Valuing new goods in a model with complementarity: Online
  newspapers}.
\newblock {\em American Economic Review\/}.

\bibitem[\protect\citeauthoryear{Gilboa and Schmeidler}{Gilboa and
  Schmeidler}{1989}]{Gilboa1989}
Gilboa, I. and D.~Schmeidler (1989).
\newblock {Maxmin expected utility with non-unique prior}.
\newblock {\em Journal of Mathematical Economics\/}.

\bibitem[\protect\citeauthoryear{Hart and Nisan}{Hart and
  Nisan}{2017}]{Hart2017}
Hart, S. and N.~Nisan (2017).
\newblock {Approximate revenue maximization with multiple items}.
\newblock {\em Journal of Economic Theory\/}.

\bibitem[\protect\citeauthoryear{Kitamura and Stoye}{Kitamura and
  Stoye}{2018}]{Kitamura2018}
Kitamura, Y. and J.~Stoye (2018).
\newblock {Nonparametric Analysis of Random Utility Models}.
\newblock {\em Econometrica\/}~{\em 86\/}(6), 1883--1909.

\bibitem[\protect\citeauthoryear{L{\'{o}}pez-Cunat}{L{\'{o}}pez-Cunat}{2000}]{Lopez-Cunat2000}
L{\'{o}}pez-Cunat, J.~M. (2000, sep).
\newblock {Adverse selection under ignorance}.
\newblock {\em Economic Theory\/}~{\em 16\/}(2), 379--399.

\bibitem[\protect\citeauthoryear{Madar{\'{a}}sz and Prat}{Madar{\'{a}}sz and
  Prat}{2017}]{Madarasz2017}
Madar{\'{a}}sz, K. and A.~Prat (2017).
\newblock {Sellers with Misspecified Models}.
\newblock {\em Review of Economic Studies\/}~{\em 84}, 790--815.

\bibitem[\protect\citeauthoryear{Marku and D\'iaz}{Marku and
  D\'iaz}{2017}]{Marku2017}
Marku, K. and S.~O. D\'iaz (2017).
\newblock {Robust Contracts in Common Agency}.
\newblock Unpublished working paper.

\bibitem[\protect\citeauthoryear{Morgenstern and Roughgarden}{Morgenstern and
  Roughgarden}{2015}]{Morgenstern2015}
Morgenstern, J. and T.~Roughgarden (2015).
\newblock {The Pseudo-Dimension of Near-Optimal Auctions}.
\newblock In {\em Advances in Neural Information Processing Systems}, pp.\
  136--144.

\bibitem[\protect\citeauthoryear{Mussa and Rosen}{Mussa and
  Rosen}{1978}]{Mussa1978}
Mussa, M. and S.~Rosen (1978).
\newblock {Monopoly and product quality}.
\newblock {\em Journal of Economic Theory\/}.

\bibitem[\protect\citeauthoryear{Rochet and Chone}{Rochet and
  Chone}{1998}]{Rochet1998}
Rochet, J.-C. and P.~Chone (1998).
\newblock {Ironing, Sweeping, and Multidimensional Screening}.
\newblock {\em Econometrica\/}.

\bibitem[\protect\citeauthoryear{Rosenthal}{Rosenthal}{2018a}]{Rosenthal2018b}
Rosenthal, M. (2018a).
\newblock {Risk Alignment}.
\newblock Unpublished working paper.

\bibitem[\protect\citeauthoryear{Rosenthal}{Rosenthal}{2018b}]{Rosenthal2018a}
Rosenthal, M. (2018b).
\newblock {Robust Incentives for Risk}.
\newblock Unpublished working paper.

\bibitem[\protect\citeauthoryear{Rubinstein and Weinberg}{Rubinstein and
  Weinberg}{2015}]{Rubinstein:2015:SMS:2764468.2764510}
Rubinstein, A. and S.~M. Weinberg (2015).
\newblock {Simple Mechanisms for a Subadditive Buyer and Applications to
  Revenue Monotonicity}.
\newblock In {\em Proceedings of the Sixteenth ACM Conference on Economics and
  Computation}, EC '15, New York, NY, USA, pp.\  377--394. ACM.

\bibitem[\protect\citeauthoryear{Segal}{Segal}{2003}]{Segal2003}
Segal, I. (2003).
\newblock {Optimal pricing mechanisms with unknown demand}.
\newblock {\em American Economic Review\/}.

\bibitem[\protect\citeauthoryear{Wilson}{Wilson}{1993}]{Wilson1993}
Wilson, R.~B. (1993).
\newblock {\em {Nonlinear Pricing}}.
\newblock Oxford University Press.

\end{thebibliography}
\end{document}